\RequirePackage{xcolor}
\documentclass[journal,twoside,print]{ieeecolor}
\usepackage{tikz}
\usetikzlibrary{arrows.meta}
\usepackage{generic}
\usepackage{cite}
\usepackage{amsmath,amssymb,amsfonts}
\usepackage{graphicx}
\usepackage{textcomp}
\usepackage{xurl}
\usepackage{booktabs}
\makeatletter
\let\NAT@parse\undefined
\makeatother
\usepackage{hyperref}
\usepackage{color}
\usepackage{mathtools}
\hypersetup{hidelinks,
 pdfauthor={Juho Bae and Navid Azizan},
 pdftitle={A Negative Answer to the Carrasco Conjecture in Continuous Time},
 pdfsubject={Absolute stability of continuous-time Lur'e systems},
 pdfkeywords={Absolute stability, frequency-domain analysis, Lur'e systems, nonlinear feedback systems, O'Shea--Zames--Falb multipliers}}
\newtheorem{theorem}{Theorem}
\newtheorem{proposition}{Proposition}
\newtheorem{corollary}{Corollary}
\newtheorem{lemma}{Lemma}
\newcommand{\statementend}{\leavevmode\unskip\nobreak\hfill$\square$}
\AddToHook{env/theorem/end}{\statementend}
\AddToHook{env/proposition/end}{\statementend}
\AddToHook{env/corollary/end}{\statementend}
\AddToHook{env/lemma/end}{\statementend}
\newcommand{\R}{\mathbb R}
\newcommand{\K}{\mathcal K}
\newcommand{\U}{\mathcal U}
\newcommand{\F}{\mathcal F}
\newcommand{\M}{M_*}
\newcommand{\ii}{\mathrm i}
\newcommand{\eqn}[1]{\eqref{#1}}
\newcommand{\norm}[1]{\lVert #1\rVert}
\newcommand{\ip}[2]{\langle #1,#2\rangle}
\newcommand{\avg}{\mathop{\rm av}\nolimits_{\tau}}
\newcommand{\real}{\operatorname{Re}}
\newcommand{\imag}{\operatorname{Im}}
\newcommand{\tv}{\mathrm{TV}}
\newcommand{\kap}{\bar k}
\newif\ifshowwritingchanges
\showwritingchangestrue

\allowdisplaybreaks[1]
\begin{document}
\title{A Negative Answer to the\\Carrasco Conjecture in Continuous Time}
\author{Juho~Bae and Navid~Azizan\endgraf%
\thanks{Juho Bae (\href{mailto:juhobae@mit.edu}{juhobae@mit.edu}) and
Navid Azizan (\href{mailto:azizan@mit.edu}{azizan@mit.edu}) are with the
Massachusetts Institute of Technology, 77 Massachusetts Avenue,
Cambridge, MA 02139, USA.}}
\maketitle
\thispagestyle{headings}

\begin{abstract}
      We disprove the Carrasco conjecture on the necessity of O'Shea--Zames--Falb multipliers for the absolute stability of continuous-time Lur'e systems. Moreover, we show that the conservatism of this criterion is unbounded, even for strictly proper plants.
\end{abstract}
\section{Introduction}
\label{sec:intro}
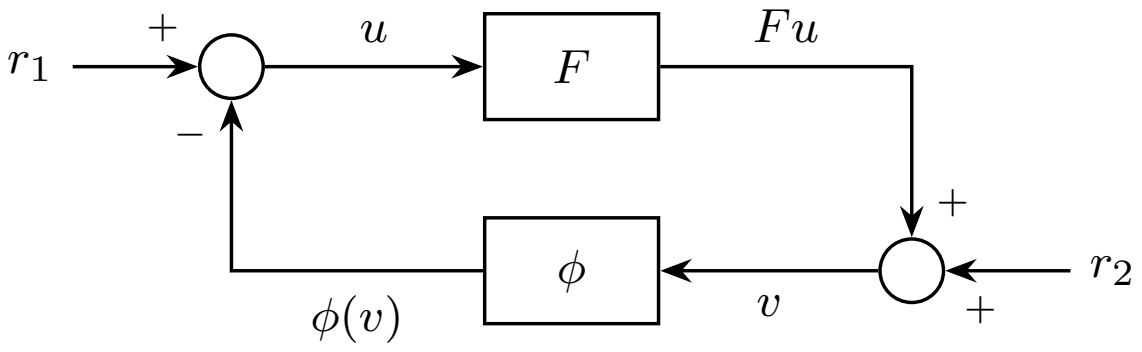
\begin{figure}[ht]
      \centering
      \begin{tikzpicture}[
          >=Stealth,
          line width=0.65pt,
          every node/.style={font=\small},
          block/.style={draw, rectangle, minimum width=1.15cm, minimum height=0.7cm, align=center},
          sum/.style={draw, circle, inner sep=0pt, minimum size=4.2mm}
        ]
        \node[sum] (sum1) at (0, 1.35) {};
        \node[block] (F) at (2.25, 1.35) {$F$};
        \node[sum] (sum2) at (4.5, 0) {};
        \node[block] (phi) at (2.25, 0) {$\phi$};

        \draw[->] (-1.05, 1.35) node[left] {$r_1$} -- (sum1.west)
          node[pos=0.72, above=1pt, font=\scriptsize] {$+$};
        \draw[->] (5.55, 0) node[right] {$r_2$} -- (sum2.east)
          node[pos=0.72, below=1pt, font=\scriptsize] {$+$};

        \draw[->] (sum1.east) -- (F.west) node[midway, above=1pt] {$u$};
        \draw[->] (F.east) -- (4.5, 1.35) node[midway, above=1pt] {$Fu$}
          -- (sum2.north) node[pos=0.80, right=1pt, font=\scriptsize] {$+$};

        \draw[->] (sum2.west) -- (phi.east) node[midway, below=1pt] {$v$};
        \draw[->] (phi.west) -- (0, 0) node[midway, below=1pt] {$\phi(v)$}
          -- (sum1.south) node[pos=0.80, left=1pt, font=\scriptsize] {$-$};
        \path ([xshift=-2pt,yshift=-2pt]current bounding box.south west)
              rectangle ([xshift=2pt,yshift=2pt]current bounding box.north east);
      \end{tikzpicture}
      \caption{A Lur'e feedback interconnection of a stable LTI plant $F$ and a static slope-restricted nonlinearity $\phi$ with two exogenous inputs $r_1$ and $r_2$.}
      \label{fig:lure}
\end{figure}

\IEEEPARstart{A}{bsolute} stability asks whether a Lur'e feedback interconnection\textemdash{}consisting of a stable linear time-invariant (LTI) plant $F$ in negative feedback with a static nonlinearity $\phi:\R\to\R$, as depicted in Fig.~\ref{fig:lure}\textemdash{}remains input--output stable for every nonlinearity in a specified class. Such loops model linear dynamics (for instance, a plant together with a linear controller) coupled with memoryless nonlinear elements such as actuator saturation. We focus on the classical class of monotone, slope-restricted nonlinearities satisfying $\phi(0)=0$ and $0\leq(\phi(a)-\phi(b))/(a-b)\leq k$ for all $a\neq b$, with prescribed slope bound $k>0$. Given $F$ and $k$, the interconnection is said to be \emph{absolutely stable} if it is $L^2$-stable for every $\phi$ in this class. Restricting $\phi$ to linear gains $\phi(v)=qv$ with $q\in[0,k]$ yields the classical Nyquist limit. However, as the falsity of Kalman's conjecture shows~\cite{cth}, stability for all linear gains $q\in[0,k]$ does not in general guarantee stability for every nonlinearity in the class, so the true absolute-stability margin can lie strictly below the Nyquist limit. Certifying absolute stability below this limit therefore requires dedicated nonlinear stability criteria.

The sharpest general frequency-domain sufficient condition is the O'Shea--Zames--Falb (OZF) multiplier theorem~\cite{oshea,zf}. An OZF multiplier takes the form $M(\omega)=1-\int_{\R}e^{\ii\omega a}\,d\mu(a)$, where $\mu$ is a nonnegative measure (an $L^1$ density plus countably many point masses) with $\mu(\R)<1$. The theorem guarantees that the feedback loop is $L^2$-stable for every admissible nonlinearity with slope bound $k$ whenever there exist such a multiplier and a constant $\delta>0$ satisfying
\begin{equation} \label{eq:ozf}
      \real\{M(\omega)(1+kF(\ii\omega))\}\geq\delta \qquad\text{for all }\omega\in\R.
\end{equation}
Carrasco, Turner, and Heath \cite[Sec.~8, Conjecture~1]{cth} conjectured that the converse holds below the Nyquist limit. Subsequent work established necessity only after enlarging the uncertainty class to non-static or lifted operators~\cite{khong,ks}, and the discrete-time counterpart of the conjecture was recently disproved~\cite{kharitenko}. Yet the original continuous-time conjecture has remained open: below the Nyquist limit, \emph{if every OZF multiplier fails, must some admissible nonlinearity destabilize the loop?}

Our answer is negative. Table~\ref{tab:plant} gives one plant $P$ from our family of fourth-order counterexamples. For a given plant, write $k_{\rm{OZF}}$ for the supremum of slope bounds $k$ admitting an OZF multiplier satisfying~\eqn{eq:ozf}, $k_{\rm{abs}}$ for the supremum of slope bounds $k$ at which the loop is absolutely stable, and $k_N$ for the Nyquist limit. For the plant in Table~\ref{tab:plant},
\begin{equation}
\begin{aligned}
      P(\ii)&=-2+\ii,\qquad P(3\ii)=-2-\ii,\\
      k_{\rm{OZF}}&=1<1.00001\leq k_{\rm{abs}},\\
      k_N&=72000036000001/84000000>2.
\end{aligned}
\label{eq:preview}
\end{equation}
In particular, $k=1$ lies strictly below the Nyquist limit. No OZF multiplier satisfies~\eqn{eq:ozf} at this slope bound, whereas the loop remains absolutely stable even at the larger slope bound in~\eqn{eq:preview}. Across our fourth-order family, $k_N/k_{\rm{OZF}}$ tends to infinity while every plant remains a counterexample at $k=1$. Moreover, we show that \emph{the conservatism of the OZF multiplier criterion is unbounded}, even for strictly proper plants. Building on the plant in Table~\ref{tab:plant}, we construct a fifth-order plant with $0<k_{\rm{OZF}}<\infty$ and $k_{\rm{abs}}=\infty$, as well as plants of order at most six with $0<k_{\rm{OZF}}<k_{\rm{abs}}<\infty$ whose ratio $k_{\rm{abs}}/k_{\rm{OZF}}$ is arbitrarily large.
\begin{table}[t]
\caption{One counterexample, $P(s)=\sum\limits_{j=0}^3 b_js^j/
 \sum\limits_{j=0}^4 a_js^j$, at $k=1$. All entries are exact integers.}
\label{tab:plant}
\centering
\begin{tabular}{@{}crr@{}}
\toprule
Power $j$ & Numerator $b_j$ & Denominator $a_j$\\
\midrule
4 & $0$ & $71999999999999$\\
3 & $35999970$ & $36000012$\\
2 & $252000000$ & $719999892000008$\\
1 & $179999970$ & $180000012$\\
0 & $-756000000$ & $648000324000009$\\
\bottomrule
\end{tabular}
\end{table}

Disproving the Carrasco conjecture requires establishing two opposing properties for the same plant: no OZF multiplier satisfies~\eqn{eq:ozf}, yet no admissible static nonlinearity destabilizes the loop. For the former, phase restrictions of OZF multipliers provide systematic obstructions. Wang, Carrasco, and Heath~\cite{wang} derived phase restrictions over frequency intervals, and Heath, Carrasco, and Zhang~\cite{harmonics} obtained dual infeasibility tests at harmonically related frequencies. Our proof uses this harmonic-duality principle at $1$ and $3$ rad/s. The deeper challenge, however, lies in proving absolute stability for every admissible static nonlinearity. In continuous time, Khong and Su~\cite{khong} established a necessary OZF condition for uniform stability over a larger class of bounded operators, leaving the original conjecture open.

A parallel picture emerged in discrete time. Su \emph{et al.}~\cite{su} decomposed the necessity problem into three components: characterizing static slope-restricted nonlinearities, obtaining a lossless quadratic separation, and restricting the multiplier to be time invariant (see also~\cite{kstv23}). Kharitenko and Scherer~\cite{ks} then proved that the discrete-time OZF multiplier criterion is exact when a single-input single-output (SISO) Lur'e system is lifted to a multivariable Kronecker structure. For the unlifted SISO system, however, Kharitenko~\cite[Example~2 and Appendix~A]{kharitenko} recently reported a counterexample. In the positive-feedback convention of~\cite{kharitenko}, the plant is
\begin{equation}
      \frac{1.1z+0.6}{z^2+1.8z+0.9},
\end{equation}
for which Kharitenko proves discrete-time absolute stability at $k=2$ (thus $k_{\rm{abs}}\geq 2$) via a quadratic constraint coupling four consecutive input--output samples, while citing the upper bound $k_{\rm{OZF}} \approx 1.8408 < 2$ numerically obtained in~\cite{ks}. Our continuous-time proof also relies on four time-shifted functions in $L^2(\R)$, combining monotonicity constraints with a frequency-domain energy bound.

\section{Problem Setting and Main Results} \label{sec:problem}
We use real-valued signals and identify functions equal almost everywhere. Write $L^2(I)$ for the square-integrable signals on an interval $I$, omitting $I$ when clear. The space $L^2_e$ consists of measurable signals on $[0,\infty)$ with $\norm f_T^2\coloneqq\int_0^T|f(t)|^2\,dt<\infty$ for every finite $T\geq0$.
\subsection{Lur'e Feedback System and Stability Margin}
Consider a real finite-dimensional state-space realization
\begin{equation}
 F(s)=d_F+C(sI-A)^{-1}B,\qquad A\ \text{Hurwitz},
\end{equation}
with scalar input and output, where $d_F\in\R$ is the direct-feedthrough term. Let $g(t)=Ce^{At}B$ for $t\geq0$ and $g(t)=0$ for $t<0$. With zero initial state, $F$ acts on locally integrable functions on $[0,\infty)$ via
\begin{equation} \label{eq:action}
      (Fu)(t)=d_Fu(t)+\int_0^t g(t-\tau)u(\tau)\,d\tau.
\end{equation}
For $u\in L^2(\R)$, we write $Fu=d_Fu+g\ast u$, where $\ast$ denotes convolution on $\R$. Since $A$ is Hurwitz, $g$ is bounded and integrable, and $d_F+\int_0^\infty g(t)e^{-\ii\omega t}\,dt=F(\ii\omega)$ for all $\omega\in\R$. By Plancherel's theorem, the induced norm of $F$ on $L^2(\R)$ is bounded by $\norm F_\infty\coloneqq\sup\limits_{\omega\in\R}|F(\ii\omega)|$. The same bound holds on $L^2([0,\infty))$ by extending the input by zero to negative times.

For $k\geq0$, let $\F_k$ consist of all static nonlinearities $\phi:\R\to\R$ satisfying $\phi(0)=0$ and
\begin{equation} \label{eq:slope}
      0\leq\frac{\phi(a)-\phi(b)}{a-b}\leq k\qquad(a\neq b).
\end{equation}

As shown in Fig.~\ref{fig:lure}, the feedback interconnection of $F$ and $\phi$ is governed by the equations
\begin{equation} \label{eq:loop}
      u=r_1-\phi(v),\qquad v=r_2+Fu,
\end{equation}
where $r_1$ and $r_2$ are exogenous inputs, and $u$ and $v$ are the inputs to $F$ and $\phi$, respectively. The interconnection~\eqn{eq:loop} is \emph{well-posed} if every pair of inputs $(r_1,r_2)\in L^2_e\times L^2_e$ yields a unique solution $(u,v)\in L^2_e\times L^2_e$ that depends causally on $(r_1,r_2)$, meaning that $u$ and $v$ on $[0,T]$ depend only on $r_1$ and $r_2$ on $[0,T]$ for every $T\geq0$.

For a fixed $\phi$, the loop~\eqn{eq:loop} is said to be $L^2$-stable if it is well-posed and every pair of inputs $r_1,r_2\in L^2([0,\infty))$ yields outputs $u,v\in L^2([0,\infty))$. Write $k_{\rm{abs}}(F)$ for the supremum of slope bounds $k\geq0$ such that~\eqn{eq:loop} is $L^2$-stable for every $\phi\in\F_k$. For our counterexamples, we establish the stronger property of a uniform $L^2$-gain bound,
\begin{equation} \label{eq:ports}
      \norm u_T+\norm v_T\leq c\big(\norm{r_1}_T+\norm{r_2}_T\big),
\end{equation}
for all $r_1,r_2\in L^2_e$, $T\geq0$, and $\phi\in\F_k$, with a common constant $c<\infty$. For a well-posed interconnection, letting $T\to\infty$ in~\eqn{eq:ports} gives the infinite-horizon gain bound for $L^2$ inputs. Conversely, truncating both inputs at $T$ and using causality yields~\eqn{eq:ports} with the same $c$.

Let $z$ denote the state of the realization $(A,B,C,d_F)$. For a constant linear gain $\phi(v)=qv$ with $1+qd_F\neq0$, the unforced closed-loop system satisfies $\dot z=Az+Bu$, where $u=-q(Cz+d_Fu)$. Eliminating $u$ yields $\dot z=A_qz$, with
\begin{equation}
      A_q=A-\frac{q}{1+qd_F}BC .
      \label{eq:Aq}
\end{equation}
As in~\cite[Def.~2]{cth}, the Nyquist limit $k_N(F)$ is the supremum of all $k>0$ such that $1+qd_F\neq0$ and $A_q$ is Hurwitz for every $q\in[0,k]$, with the realization $(A,B,C,d_F)$ held fixed.

\subsection{OZF Multipliers and the Conjecture}
For $f\in L^1(\R;\mathbb C)$, we define its Fourier transform by
\begin{equation}\label{eq:fourier}
      \widehat f(\omega)=\frac{1}{\sqrt{2\pi}}\int_{\R}e^{-\ii\omega t}f(t)\,dt.
\end{equation}
By Plancherel's theorem, this transform extends uniquely from $L^1\cap L^2$ to a unitary operator on $L^2(\R;\mathbb C)$. For $a\in\R$, the time-shift operator $(T_a f)(t)\coloneqq f(t+a)$ has Fourier symbol $e^{\ii\omega a}$, i.e., $\widehat{T_a f}(\omega)=e^{\ii\omega a}\widehat f(\omega)$. Similarly, for $h\in L^1(\R)$, the convolution operator $f\mapsto h\ast f$ has Fourier symbol $\sqrt{2\pi}\,\widehat h(\omega)$ under~\eqn{eq:fourier}.

For general slope-restricted nonlinearities, we use the class of \emph{positive} OZF multipliers~\cite[Def.~4]{cth}, which consists of all functions of the form
\begin{equation}\label{eq:positive}
      M(\omega)=1-\int_{\R}h(t)e^{-\ii\omega t}\,dt-\sum\limits_n c_n e^{-\ii\omega t_n},
\end{equation}
where $h\in L^1(\R)$ is nonnegative, the $c_n$ are nonnegative weights at countably many shifts $t_n\in\R$, and $\norm h_{L^1}+\sum\limits_n c_n<1$. If the nonlinearity is also odd, one may use the larger \emph{signed} class~\cite[Def.~3 and Th.~1]{cth}, which allows either sign for $h$ and $c_n$ subject to $\norm h_{L^1}+\sum\limits_n |c_n|<1$. 

With the change of variables $a=-t$, every multiplier in positive or signed class can be written as
\begin{equation} \label{eq:class}
      M(\omega)=1-\int_{\R}e^{\ii\omega a}\,d\mu(a),
\end{equation}
where $\mu=h(-a)\,da+\sum\limits_n c_n\delta_{-t_n}$ is a finite real signed Borel measure on $\R$ with total variation $\norm{\mu}_{\tv}\leq\norm h_{L^1}+\sum\limits_n|c_n|<1$. We define the \emph{enlarged signed} class to consist of all functions of the form~\eqn{eq:class}, where $\mu$ is any finite real signed Borel measure on $\R$ satisfying $\norm{\mu}_{\tv}\leq1$.

Let $G_{F,k}=1+kF$ for $k\geq0$. For fixed $M$,~\eqn{eq:ozf} reads
\begin{equation} \label{eq:strict}
      J_{F,k}(\omega)\coloneqq\real\{M(\omega)G_{F,k}(\ii\omega)\} \geq \delta \quad\text{for all }\omega\in\R,
\end{equation}
for some $\delta>0$. We call $(M,\delta)$ a \emph{strict OZF certificate} when $M$ belongs to the positive class~\eqn{eq:positive} and~\eqn{eq:strict} holds. We define the \emph{OZF margin} $k_{\rm{OZF}}(F)$ as the supremum of slope bounds $k\geq0$ admitting a strict OZF certificate.

\emph{Carrasco conjecture}~\cite[Conjecture~1]{cth}. Given a stable plant $F$ and $0<k<k_N(F)$, if there is no strict OZF certificate, then some $\phi\in\F_k$ yields a loop~\eqn{eq:loop} that fails to be $L^2$-stable.

While we state the conjecture for the positive class, our counterexample remains valid even if $M$ in~\eqn{eq:strict} is allowed to range over the enlarged signed class.

\subsection{The Counterexample}
Choose any $0<r\leq10^{-6}$ and set $\varepsilon\coloneqq 144r/(72-r^2)$. Define
\begin{align}
      Q(s)&=(s^2+1)(s^2+9),\notag\\
      D_1(s)&=\frac{s^3-3s^2+5s+9}{4}
            +\frac{r(s^2+1)(2s+3)}{24},\notag\\
      N_1(s)&=\frac{s^3+2s^2+5s-6}{2}
            +\frac{r(s^2+1)(1-s)}{8},\label{eq:data}\\
      D&=Q+\varepsilon D_1,\qquad N=Q+\varepsilon N_1,\notag\\
      P&=\frac{N-D}{D},\qquad G=1+P=\frac{N}{D}.\notag
\end{align}
We write $P_r$ for $P$ when we wish to emphasize its dependence on $r$, and abbreviate $G_{P,k}$ to $G_k$, so that $G_1=G$. Clearing denominators at $r=10^{-6}$ yields the plant in Table~\ref{tab:plant}. Throughout the proofs, all terminating decimals denote exact rational numbers.

The cubic polynomials $D_1$ and $N_1$ are chosen so that $G(\ii)=-1+\ii$ and $G(3\ii)=-1-\ii$ for every $0<r\leq10^{-6}$. As we show in Section~\ref{subsec:two_freq}, these two values ensure that for every $k\geq1$, no multiplier in the enlarged signed class can make both $J_{P,k}(1)$ and $J_{P,k}(3)$ positive. Thus, $P$ admits no strict OZF certificate for any $k\geq1$.

\begin{theorem}[Fourth-order counterexamples]\phantomsection\label{thm:main}
      For every $0<r\leq10^{-6}$, $P_r$ is stable, strictly proper, and has McMillan degree four. Its margins satisfy
      \begin{equation} \label{eq:main}
      \begin{aligned}
            k_{\rm{OZF}}&=1,\qquad k_{\rm{abs}}\geq\kap\coloneqq 1+10^{-5},\\
            k_N&=(36/\varepsilon+9+r/2)/21\\
            &=6/(7r)+3/7+r/84>2.
      \end{aligned}
      \end{equation}

      For every $0\leq k<1$, there exists a strict OZF certificate with a multiplier that is rational in $\ii\omega$ and has $c_n=0$ for all $n$ in~\eqn{eq:positive}. For every $k\geq1$, no multiplier in the enlarged signed class satisfies~\eqn{eq:strict}. At $k=1$, however, a nonzero multiplier in that class satisfies $J_{P,1}(\omega)\geq0$ for all $\omega\in\R$.

      The feedback interconnection with plant $P_r$ is absolutely stable at $k=\kap$ and satisfies the uniform $L^2$-gain bound~\eqn{eq:ports}. For each fixed minimal realization of $P_r$, the origin of the unforced closed-loop system is globally exponentially stable uniformly over $\phi\in\F_{\kap}$.
\end{theorem}

Theorem~\ref{thm:main} thus establishes that $P_r$ is a counterexample to the Carrasco conjecture for every $k\in[1,\kap]$. Moreover,~\eqn{eq:main} implies that
\begin{equation}
      \frac{k_N(P_r)}{k_{\rm{OZF}}(P_r)}\longrightarrow\infty
      \quad\text{as }r\downarrow0.
\end{equation}
Thus the conjecture can fail even when the slope bound is an arbitrarily small fraction of the Nyquist limit.

\subsection{Unbounded Conservatism}
Theorem~\ref{thm:main} shows that the OZF criterion can underestimate the absolute-stability margin. Since the Nyquist limit is only an upper bound on this margin, the divergence of $k_N/k_{\rm{OZF}}$ leaves open how large the ratio $k_{\rm{abs}}/k_{\rm{OZF}}$ can be. We show that this ratio is unbounded even for strictly proper plants.

\begin{theorem}[Unbounded conservatism]\phantomsection\label{thm:infinite}
There exists a stable, strictly proper, real rational SISO plant $F$ of McMillan degree five such that
\begin{equation}
      0<k_{\rm{OZF}}(F)<\infty,\qquad k_{\rm{abs}}(F)=\infty,
\end{equation}
and for which, at every finite $k\geq0$, the loop~\eqn{eq:loop} is well-posed and satisfies~\eqn{eq:ports} with a constant $c_k$ common to all $\phi\in\F_k$.
\end{theorem}

The ratio $k_{\rm{abs}}/k_{\rm{OZF}}$ can also be arbitrarily large when both margins are finite, as we show in Section~\ref{sec:finite}.
\begin{corollary}[Finite margins]\phantomsection\label{cor:finite}
For every $R>0$ there is a stable, strictly proper, real rational SISO plant $H$ of McMillan degree at most six with
\begin{equation}
 0<k_{\rm{OZF}}(H)<k_{\rm{abs}}(H)<\infty,\qquad
 \frac{k_{\rm{abs}}(H)}{k_{\rm{OZF}}(H)}>R.
\end{equation}
\end{corollary}
\section{The Nyquist Limit and the OZF Margin} \label{sec:freq}
We compute the Nyquist limit of $P_r$ and show that $P_r$ admits a strict OZF certificate if and only if $0\leq k<1$. At $k=1$, we construct a nonzero multiplier in the enlarged signed class for which $J_{P,1}$ is nonnegative on $\R$. For this multiplier, we derive quantitative lower bounds on $J_{P,1}$ that will be used in the proof of absolute stability.

\subsection{Stability under Constant Linear Feedback}
By~\eqn{eq:data}, $D$ is monic of degree four and $N-D$ has degree at most three, so $P_r=(N-D)/D$ is strictly proper. To compute $k_N(P_r)$, we use the controllable canonical realization $(A,B,C,0)$ of $P_r$ with $\det(sI-A)=D(s)$. For a constant linear gain $\phi(v)=qv$ with $q\geq0$,~\eqn{eq:Aq} gives $A_q=A-qBC$. The matrix determinant lemma yields
\begin{equation}
      \begin{aligned}
            \det(sI-A_q)&=D(s)(1+qP_r(s))\\
            &=D(s)+q(N(s)-D(s))\\
            &=s^4+c_3s^3+c_2s^2+c_1s+c_0.
      \end{aligned}
\end{equation}
Expanding~\eqn{eq:data} gives
\begin{align}
      c_3/\varepsilon&=(1+q)/4+r(2-5q)/24,\notag\\
      c_1/\varepsilon&=5(1+q)/4+r(2-5q)/24,\notag\\
      c_2&=10+\varepsilon[(7q-3)/4+r/8],\label{eq:linear_coeff}\\
      c_0&=9+\varepsilon[(9-21q)/4+r/8].\notag
\end{align}
The constant term $c_0$ decreases linearly with $q$ and vanishes at $\kappa\coloneqq(36/\varepsilon+9+r/2)/21$. Thus $A_\kappa$ has an eigenvalue at the origin. To prove that $k_N(P_r)=\kappa$, it remains to show that $A_q$ is Hurwitz for every $0\leq q<\kappa$.

Fix $0\leq q<\kappa$, so $c_0>0$. Since $0<\varepsilon<3\cdot10^{-6}$, the last two lines of~\eqn{eq:linear_coeff} give $c_2>9$ and $c_0<10$. We now bound the ratio $c_1/c_3$ that appears in the Routh array. Using $|2-5q|\leq5(1+q)$ and $r\leq10^{-6}$ in the first line of~\eqn{eq:linear_coeff}, we obtain
\begin{equation}
      \frac{1}{5}<\frac{c_3}{\varepsilon(1+q)}=\frac{1}{4}+\frac{r(2-5q)}{24(1+q)}<\frac{1}{3}.
\end{equation}
In particular, $c_3>0$. Since $c_1-c_3=\varepsilon(1+q)$, it follows that $t\coloneqq c_1/c_3=1+\varepsilon(1+q)/c_3$ lies in $(4,6)$. In terms of $t$, the first column of the Routh array is
\begin{equation}
      1,\quad c_3,\quad c_2-t,\quad c_3\frac{t(c_2-t)-c_0}{c_2-t},\quad c_0.
\end{equation}
Since $c_2-t>3$ and $t>4$, we have $t(c_2-t)>12>c_0$. All entries are therefore positive, so $A_q$ is Hurwitz by the Routh--Hurwitz criterion. In particular, taking $q=0$ shows that $D$ is Hurwitz and hence that $P_r$ is stable.

For $k\geq\kappa$, the interval $[0,k]$ contains the gain $q=\kappa$ at which $A_q$ has a zero eigenvalue. Hence $k_N(P_r)=\kappa$. Substituting $\varepsilon=144r/(72-r^2)$ yields the expression in~\eqn{eq:main} and, at $r=10^{-6}$, the value in~\eqn{eq:preview}.

Finally, since $N-D=\varepsilon(N_1-D_1)$, a pole--zero cancellation in $P_r$ would require $D$ and $N_1-D_1$ to share a root. The latter polynomial is cubic because its coefficient of $s^3$ is $1/4-5r/24>0$. Evaluating the $7\times7$ Sylvester determinant gives 
\begin{equation}
      \operatorname{Res}_s(D,N_1-D_1) = \frac{200(5r^2-6r+90)^2}{72-r^2}>0.
\end{equation}
Thus $D$ and $N-D$ are coprime, and the McMillan degree of $P_r$ is four.

\subsection{Nonexistence of Strict OZF Certificates for \texorpdfstring{$k\geq1$}{k >= 1}} \label{subsec:two_freq}
We now show that no multiplier in the enlarged signed class satisfies~\eqn{eq:strict} for $k\geq1$. For $F=P_r$,~\eqn{eq:strict} would require both $J_{P,k}(1)$ and $J_{P,k}(3)$ to be positive. Following~\cite{harmonics}, we rule this out by showing that $3J_{P,k}(1)+J_{P,k}(3)\leq0$ for every multiplier in the class.

First consider $k=1$, so that $G_1=G=1+P_r$. At $s=\ii$ and $s=3\ii$, we have $Q(s)=0$, so $G(s)=N(s)/D(s)$ reduces to $N_1(s)/D_1(s)$. Evaluating the cubics in~\eqn{eq:data} gives
\begin{equation}\label{eq:interp}
      \begin{aligned}
            G(\ii) &=\frac{N_1(\ii)}{D_1(\ii)}=\frac{-4+2\ii}{3+\ii}=-1+\ii,\\
            G(3\ii) &=\frac{N_1(3\ii)}{D_1(3\ii)}=\frac{-12-r-\ii(6-3r)}{9-r-\ii(3+2r)}=-1-\ii.
      \end{aligned}
\end{equation}
Fix a multiplier $M$ in the enlarged signed class and let $\mu$ be the measure in~\eqn{eq:class}. Substituting~\eqn{eq:class} and~\eqn{eq:interp} into the definition of $J_{P,1}$ gives
\begin{equation}
      \begin{aligned}
            J_{P,1}(1) &=-1+\int_{\R}(\cos a+\sin a)\,d\mu(a), \\
            J_{P,1}(3) &=-1+\int_{\R}(\cos 3a-\sin 3a)\,d\mu(a).
      \end{aligned}
\end{equation}
By the triple-angle identities $\cos 3a = 4\cos^3 a-3\cos a$ and $-\sin 3a = 4\sin^3 a-3\sin a$, it follows that
\begin{align} \label{eq:dual}
      &3J_{P,1}(1)+J_{P,1}(3)\notag\\
      &\qquad=-4+4\int_{\R}(\cos^3 a+\sin^3 a)\,d\mu(a)\leq0.
\end{align}
Indeed, $|\cos^3 a+\sin^3 a|\leq|\cos a|^3+|\sin a|^3\leq\cos^2 a+\sin^2 a=1$. Thus the absolute value of the integral in~\eqn{eq:dual} is at most $\norm{\mu}_{\tv}\leq1$.

Now consider $k\geq1$. By~\eqn{eq:class}, $|1-M(\omega)|\leq\norm{\mu}_{\tv}\leq1$, so $\real M(\omega)\geq0$ for every $\omega$. Since $G_k=kG+(1-k)$, we have
\begin{align}
      J_{P,k}(\omega)
      &=kJ_{P,1}(\omega)+(1-k)\real M(\omega) \notag \\
      &\leq kJ_{P,1}(\omega).
\end{align}
Combining this with~\eqn{eq:dual} gives
\begin{equation}
      3J_{P,k}(1)+J_{P,k}(3)\leq0.
\end{equation}
This proves the claim. For related phase restrictions on multipliers for nonlinearities with monotone bounds, see~\cite{hc25}.

The next lemma requires the frequency responses of $F$ and $P_r$ to be close only at $1$ and $3$ rad/s. This allows us to bound the OZF margin in Section~\ref{sec:cons}, where the two responses differ substantially at high frequencies.
\begin{lemma}\phantomsection\label{lem:two_freq_robust}
Let $\eta\coloneqq4\cdot10^{-9}$ and $k_1\coloneqq1+5\cdot10^{-8}$. Fix $0<r\leq10^{-6}$ and suppose that $F$ satisfies
\begin{equation}\label{eq:two_close}
      |F(\ii j)-P_r(\ii j)|\leq\eta, \qquad j=1,3.
\end{equation}
Then for every $k\geq k_1$ and every $M$ in the enlarged signed class, $J_{F,k}(1)\leq0$ or $J_{F,k}(3)\leq0$.
\end{lemma}
\begin{proof}
Fix $k\geq k_1$ and a multiplier $M$ in the enlarged signed class. By~\eqn{eq:dual}, we can choose $j\in\{1,3\}$ such that $J_{P,1}(j)\leq0$. The choice of $j$ may depend on $M$. We show that $J_{F,k}(j)\leq0$ at this same frequency.

Set $\sigma_1=1$ and $\sigma_3=-1$. By~\eqn{eq:interp}, $G(\ii j)=-1+\ii\sigma_j$ and $P_r(\ii j)=-2+\ii\sigma_j$. Write $G_{F,k}(\ii j)=-\alpha_j+\ii\sigma_j\beta_j$ with $\alpha_j,\beta_j\in\R$. It then follows
\begin{equation}
      G_{F,k}(\ii j)=\beta_jG(\ii j)-(\alpha_j-\beta_j).
\end{equation}
Multiplying by $M(j)$ and taking real parts gives
\begin{equation}
      J_{F,k}(j)=\beta_j J_{P,1}(j)-(\alpha_j-\beta_j)\real M(j).
\end{equation}
Since $J_{P,1}(j)\leq0$ and $\real M(j)\geq0$, it suffices to show that $\alpha_j\geq\beta_j>0$.

By~\eqn{eq:two_close}, $G_{F,k}(\ii j)$ differs from $1+kP_r(\ii j)=1-2k+\ii\sigma_j k$ by at most $k\eta$. Comparing real and imaginary parts gives
\begin{equation}
      \alpha_j\geq 2k-1-k\eta,\qquad k(1-\eta)\leq\beta_j\leq k(1+\eta).
\end{equation}
In particular, $\beta_j>0$ and
\begin{equation}
      \begin{aligned}
            \alpha_j-\beta_j&\geq k(1-2\eta)-1\\
            &\geq k_1(1-2\eta)-1>0.
      \end{aligned}
\end{equation}
Hence $J_{F,k}(j)\leq0$.
\end{proof}
\subsection{A Multiplier for the Non-Strict Inequality at \texorpdfstring{$k=1$}{k = 1}} \label{subsec:nonstrict_freq}
We return to the nominal plant $P_r$. At $k=1$, no multiplier in the enlarged signed class can make $J_{P,1}$ strictly positive at both $1$ and $3$ rad/s. We now construct a nonzero multiplier $\M$ in this class such that
\begin{equation} \label{eq:nonnegative}
      w(\omega)\coloneqq \real\{\M(\omega)G(\ii\omega)\}\geq0 \quad\text{for all }\omega\in\R.
\end{equation}
In the next subsection, we modify $\M$ to obtain strict OZF certificates for $0\leq k<1$. The proof of absolute stability for $1\leq k\leq\kap$ uses the lower bounds on $w$ established below in Lemma~\ref{lem:freq}.

By~\eqn{eq:dual}, $3w(1)+w(3)\leq0$, so~\eqn{eq:nonnegative} requires $w(1)=w(3)=0$. To find suitable values for $\M(1)$ and $\M(3)$, consider $I-T_a$. Its measure in~\eqn{eq:class} is $\delta_a$, so the weighted sum in~\eqn{eq:dual} is $-4+4(\cos^3 a+\sin^3 a)$. This sum vanishes at $a=\pi/2$.

Let $d_*=\pi/2$, $S=T_{d_*}$, and $\K=\{-3,-1,1,3\}$. For $j\in\K$, set $\sigma_j=\sin(jd_*)\in\{-1,1\}$. By~\eqn{eq:interp} and conjugate symmetry, the Fourier symbol of $I-S$ at $\omega=j$ is
\begin{equation}
      m_j\coloneqq 1-e^{\ii j d_*}=1-\ii\sigma_j=-G(\ii j).
\end{equation}
Thus any multiplier with $\M(j)=m_j$ gives $w(j)=\real\{-m_j^2\}=0$, since $m_j^2=-2\ii\sigma_j$.

If~\eqn{eq:nonnegative} holds, each $j\in\K$ is a minimum of $w$. For a differentiable multiplier we therefore need $w'(j)=0$. With primes denoting differentiation with respect to $\omega$, the product rule gives
\begin{equation}
      w'(j)=\real\{\M'(j)G(\ii j)\}+\real\!\left\{m_j\left.\frac{dG(\ii\omega)}{d\omega}\right|_{\omega=j}\right\}.
\end{equation}
The coefficients in~\eqn{eq:data} make the second term zero, as we verify in Lemma~\ref{lem:freq}. For $I-S$, the first term is $-d_*\sigma_j\ne0$, since the derivative of its symbol at $j$ is $d_*\sigma_j$. To make this term zero, it suffices to impose $\M'(j)=0$.

We can set $\M'(j)=0$ without changing the values $\M(j)=m_j$ by introducing a second time-shift operator $S^{-3}=T_{-3d_*}$. Since $-3d_*=d_*-2\pi$, the Fourier symbols of $S$ and $S^{-3}$ agree at every integer frequency. Their derivatives at $j$ are $\ii d_*e^{\ii j d_*}$ and $-3\ii d_*e^{\ii j d_*}$, respectively. Thus $\M=I-\alpha S-\beta S^{-3}$ satisfies $\M(j)=m_j$ and $\M'(j)=0$ if $\alpha+\beta=1$ and $\alpha-3\beta=0$. Solving gives
\begin{equation}\label{eq:twoshifts}
      \M=I-\frac{3S+S^{-3}}{4}.
\end{equation}
The two weights are positive and sum to one, so $\M$ belongs to the enlarged signed class. We also write $\M(\omega)$ for its Fourier symbol. With $\theta=\omega d_*$, the triple-angle identities give
\begin{align} \label{eq:weight}
      \M(\omega) &= 1-\tfrac14(3e^{\ii\theta}+e^{-3\ii\theta})\notag\\
      &= 1-\cos^3\theta-\ii\sin^3\theta,\notag\\
      m(\omega)&\coloneqq \real\M(\omega)=1-\cos^3\theta.
\end{align}
For $j\in\K$, we have $\M(j)=m_j$ and $m(j)=\real m_j=1$. By~\eqn{eq:twoshifts} and the triangle inequality, $|\M|\leq2$. We will also need a bound on $|\M|$ proportional to $m$, since both $\M$ and $m$ vanish at every multiple of $4$ rad/s. By~\eqn{eq:weight}, $|\imag\M|=|\sin\theta|^3\leq\sin^2\theta\leq1-\cos^3\theta=m$, so $|\M|\leq\sqrt2\,m$.

To prove~\eqn{eq:nonnegative}, we use different estimates near the zeros of $Q(\ii\omega)$ and away from them. Away from these zeros, $\varepsilon N_1(\ii\omega)$ and $\varepsilon D_1(\ii\omega)$ are small relative to $Q(\ii\omega)$, so $G(\ii\omega)=N(\ii\omega)/D(\ii\omega)$ is close to one. Near the zeros of $Q(\ii\omega)$, this approximation breaks down. We therefore multiply $w$ by $|D(\ii\omega)|^2$ to eliminate the denominator. Define
\begin{equation}
      W(\omega)\coloneqq w(\omega)|D(\ii\omega)|^2,
      \qquad q(\omega)\coloneqq Q(\ii\omega).
\end{equation}
Since $D$ is Hurwitz, $|D(\ii\omega)|^2>0$ for all $\omega\in\R$, so $W$ and $w$ have the same sign. Here and in Section~\ref{sec:sep}, we omit the argument $\ii\omega$ of transfer functions and polynomials when it is clear from the context. Since $q$ is real, expanding $W=\real\{\M N\overline D\}$ gives the nonnegative term $mq^2$ plus terms proportional to $\varepsilon$ and $\varepsilon^2$.

The zeros of $q$ are precisely the elements of $\K$. For each $j\in\K$, let $\U_j=\{\omega\in\R:|\omega-j|\leq1/128\}$ and set $\U=\bigcup\limits_{j\in\K}\U_j$.
\begin{lemma}\phantomsection\label{lem:freq}
On $\U$, we have $0.99\leq m\leq1.01$ and $W\geq0.97q^2$. Outside $\U$, we have $|G-1|\leq0.02$ and $w\geq0.97m$. In particular, $w\geq0$ on $\R$.
\end{lemma}
\begin{proof}
Near each $j\in\K$, the term $mq^2$ vanishes quadratically, so even a small error in approximating $W$ by $mq^2$ could change its sign. We show that the error $W-mq^2$ and its first derivative vanish at $j$ and then bound its second derivative.

\emph{Step 1. Verifying $W'(j)=0$ for $j\in\K$.} Since $w(j)=0$, we have $W(j)=0$ and $W'(j)=|D(\ii j)|^2w'(j)$. As $\M'(j)=0$ and $G(\ii j)=-m_j$, the quotient rule gives
\begin{equation}
      w'(j)=\left.\real\!\left\{m_j\frac{N'+m_jD'}{D}\right\}\right|_{\omega=j}.
\end{equation}
Using $|D|^2/D=\overline D$ and $D(\ii j)=\varepsilon D_1(\ii j)$, we obtain $W'(j)=\varepsilon\Gamma_j$, where
\begin{equation}\label{eq:gamma}
      \Gamma_j\coloneqq\left.\real\!\left\{m_j(N'+m_jD')\overline{D_1}\right\}\right|_{\omega=j}.
\end{equation}

We now show how the cubics in~\eqn{eq:data} were chosen to give $\Gamma_1=\Gamma_3=0$. Prescribing $G(\ii j)$ for $j=1,3$ fixes only the ratio $N_1(\ii j)/D_1(\ii j)$. We may choose nonzero values for $D_1(\ii j)$ and set $N_1(\ii j)=-m_jD_1(\ii j)$. For this calculation we also treat $\varepsilon$ as a free positive parameter.

Substituting $N=q+\varepsilon N_1$ and $D=q+\varepsilon D_1$ in~\eqn{eq:gamma} and using $m_j(1+m_j)=1-3\ii\sigma_j$ gives
\begin{equation}
      \begin{aligned}
            \Gamma_j& = q'(j)\real\{(1-3\ii\sigma_j)\overline{D_1(\ii j)}\}\\
            &\quad{}+\varepsilon\real\{m_jL_j\overline{D_1(\ii j)}\},\\
            L_j&\coloneqq\left.(N_1'+m_j D_1')\right|_{\omega=j}.
      \end{aligned}
\end{equation}
At $j=1$, the first term vanishes if $\real D_1(\ii)=3\imag D_1(\ii)$. Choose $D_1(\ii)=3+\ii$ and write $D_1(3\ii)=c+\ii b$.

To compute $L_1$ and $L_3$, let $f(s)=\sum\limits_{\ell=0}^3 f_\ell s^\ell$ denote either $D_1(s)$ or $N_1(s)$. Writing $f(\ii j)=R_j+\ii I_j$ for $j=1,3$, we have
\begin{equation}
      R_j=f_0-j^2f_2,\qquad I_j=j(f_1-j^2f_3).
\end{equation}
These two complex values uniquely determine the coefficients:
\begin{equation}\label{eq:cubic}
      \begin{aligned}
            f_2&=(R_1-R_3)/8, & f_0&=R_1+f_2,\\
            f_3&=(I_1-I_3/3)/8, & f_1&=I_1+f_3.
      \end{aligned}
\end{equation}
Substituting these coefficients into $\tfrac{d}{d\omega}f(\ii\omega)=-2\omega f_2+\ii(f_1-3\omega^2f_3)$ yields
\begin{equation}
      \begin{aligned}
            L_1&=1+b/3+\ii(3-c/3),\\
            L_3&=3-b/3-\ii(9+c/3).
      \end{aligned}
\end{equation}
At $j=1$, only the term proportional to $\varepsilon$ remains, so
\begin{equation}
      \Gamma_1=\varepsilon\real\{(1-\ii)L_1(3-\ii)\}=\tfrac{2\varepsilon}{3}(21+b-2c).
\end{equation}
Thus $\Gamma_1=0$ requires $b=2c-21$. At $j=3$, we use $q'(3)=48$ and $\sigma_3=-1$, then substitute $b=2c-21$ in the coefficient of $\varepsilon$. This gives
\begin{equation}
      \begin{aligned}
            \Gamma_3&=48(c+3b)+\varepsilon\real\{(1+\ii)L_3(c-\ii b)\}\\
            &=48(c+3b)+\varepsilon\big[168-\tfrac73(c-9)^2\big].
      \end{aligned}
\end{equation}
The first term vanishes at $c=9$, $b=-3$, leaving $168\varepsilon>0$. To offset this positive term while keeping $\Gamma_1=0$, put $c=9-r$ and $b=-3-2r$. Then $c+3b=-7r$, so
\begin{equation}
      \Gamma_1=0,\qquad \Gamma_3=-336r+168\varepsilon-\tfrac73\varepsilon r^2.
\end{equation}
Solving $\Gamma_3=0$ gives $\varepsilon=144r/(72-r^2)$. The values of $D_1$ and $N_1$ now match~\eqn{eq:interp}, so~\eqn{eq:cubic} recovers the cubics in~\eqn{eq:data}. Hence $W'(1)=W'(3)=0$. By conjugate symmetry $W$ is even, so $W'(-1)=W'(-3)=0$ as well.

\emph{Step 2. Bounds on $\U$.} Fix $\omega\in\U_j$ and put $\nu=\omega-j$. Since $\cos(jd_*)=0$, we have $|\cos\theta|\leq d_*|\nu|\leq\pi/256$. Thus $0.99\leq m\leq1.01$ by~\eqn{eq:weight}.

For $q(\omega)=\omega^4-10\omega^2+9$, we have $|q'(j)|\in\{16,48\}$ and $|q''(\omega)|=|12\omega^2-20|<100$ on $\U$. The mean value theorem gives $|q'(\omega)-q'(j)|\leq100/128<1$. Hence $15\leq|q'|<49$ throughout $\U_j$. Applying the same theorem to $q$ and using $q(j)=0$ yields
\begin{equation}\label{eq:qbound}
      15|\nu|\leq|q(\omega)|\leq49|\nu|\leq49/128.
\end{equation}

Since $m\geq0.99$ on $\U$, the desired lower bound $W\geq0.97q^2$ follows if $|W-mq^2|\leq0.02q^2$. Expanding $N\overline D$ gives
\begin{equation}
      \begin{aligned}
            R&\coloneqq W-mq^2\\
            &=\real\{\M[\varepsilon q(N_1+\overline{D_1})+\varepsilon^2N_1\overline{D_1}]\}.
      \end{aligned}
\end{equation}
To estimate $R''$ by the product rule, we bound each of the functions $q$, $N_1$, $D_1$, and $\M$ together with its first two derivatives. In deriving~\eqn{eq:qbound}, we have already shown that $|q|,|q'|,|q''|<100$ on $\U$. For $f\in\{N_1,D_1\}$, let $A_f=\sum\limits_{\ell=0}^3|f_\ell|4^\ell$. By~\eqn{eq:data}, $A_{N_1}\leq61+85r/8$ and $A_{D_1}\leq141/4+187r/24$. Thus $|f|\leq A_f<100$ on $|\omega|\leq4$. The same bound holds for the first two derivatives, since each term in $A_f$ is multiplied by $\ell/4$ and $\ell(\ell-1)/16$, respectively, both of which are at most one for $\ell\leq3$. Finally,~\eqn{eq:twoshifts} gives $|\M|\leq2$, $|\M'|\leq3\pi/4$, and $|\M''|\leq3\pi^2/4<8$.

Applying the product rule twice and using $\varepsilon<3\cdot10^{-6}$, we obtain
\begin{equation}
      |R''|\leq9\cdot8\cdot100^2(2\varepsilon+\varepsilon^2)<5.
\end{equation}
Step~1 and $q(j)=0$ give $R(j)=R'(j)=0$. Taylor's theorem now yields $|R(\omega)|\leq2.5\nu^2$. Using~\eqn{eq:qbound} to compare this error with $q^2$, we obtain
\begin{equation}
      W\geq0.99q^2-2.5\nu^2\geq(0.99-2.5/15^2)q^2\geq0.97q^2.
\end{equation}

\emph{Step 3. Bounds outside $\U$.} Since $q\ne0$ outside $\U$, we divide $N$ and $D$ by $q$ and estimate $|G-1|$ by bounding $|\varepsilon f/q|$ for $f\in\{N_1,D_1\}$.

First suppose $|\omega|\leq4$. Since $\omega\notin\U$, we have $|\omega^2-j^2|=\big||\omega|-j\big|(|\omega|+j)\geq1/128$ for $j=1,3$. Moreover, $|\omega^2-1|+|\omega^2-9|\geq8$, so at least one of these two quantities is at least $4$. Hence $|q|=|\omega^2-1|\,|\omega^2-9|\geq1/32$. Using $|f|<100$ from Step~2, we obtain $|\varepsilon f/q|\leq3\cdot10^{-6}\cdot100\cdot32=0.0096$.

For $|\omega|\geq4$, the factorization of $q$ gives
\begin{equation}
      |q|/|\omega|^4\geq(1-1/16)(1-9/16)>1/3.
\end{equation}
Since $f$ has degree at most three and $|\omega|/4\geq1$, the bound $A_f<100$ from Step~2 gives $|f|\leq A_f(|\omega|/4)^3\leq2|\omega|^3$. Hence $|\varepsilon f/q|\leq6\varepsilon/|\omega|<0.0096$ in this range as well. Combining the two ranges yields
\begin{equation}
      |G-1|=\left|\frac{\varepsilon N_1/q-\varepsilon D_1/q}{1+\varepsilon D_1/q}\right|\leq\frac{2(0.0096)}{1-0.0096}<0.02.
\end{equation}
Since $m$ can vanish outside $\U$, we bound $|w-m|$ in terms of $m$ itself. Using $w=m+\real\{\M(G-1)\}$ and $|\M|\leq\sqrt2\,m$ gives
\begin{equation}
      w\geq m-|\M||G-1|\geq(1-0.02\sqrt2)m\geq0.97m.
\end{equation}
Since $m\geq0$ and $|D|^2>0$, the bounds on $\U$ and its complement prove~\eqn{eq:nonnegative}.
\end{proof}
\subsection{Strict OZF Certificates for \texorpdfstring{$0\leq k<1$}{0 <= k < 1}}
Fix $0\leq k<1$. The multiplier $\M$ in~\eqn{eq:twoshifts} vanishes at $\omega=0$, and its two shift weights sum to one. We show that multiplying both weights by a common factor slightly below one yields a strict OZF certificate.

Since $G_k=kG+(1-k)$, Lemma~\ref{lem:freq} gives
\begin{equation}
      \real\{\M G_k\}=kw+(1-k)m\geq(1-k)m.
\end{equation}
On $\U$, we have $m\geq0.99$, so $\real\{\M G_k\}\geq0.99(1-k)>0$. Outside $\U$, $m$ can vanish, but the constant multiplier $1$ gives a positive lower bound. Indeed, Lemma~\ref{lem:freq} gives $|G_k-1|=k|G-1|\leq0.02$ there, so $\real G_k\geq0.98$.

We combine the two multipliers by setting
\begin{equation}
      M_\rho(\omega)\coloneqq (1-\rho)\M(\omega)+\rho,\qquad 0<\rho<1.
\end{equation}
Since $P_r$ is stable, $L\coloneqq\sup\limits_{\omega\in\U}|G_k(\ii\omega)|$ is finite. Using $\real G_k\geq-L$ on $\U$ and $\real\{\M G_k\}\geq0$ outside $\U$, we obtain
\begin{equation}
      \real\{M_\rho G_k\}\geq
      \begin{cases}
            (1-\rho)0.99(1-k)-\rho L,& \omega\in\U,\\
            0.98\rho,& \omega\notin\U.
      \end{cases}
\end{equation}
The first bound tends to $0.99(1-k)>0$ as $\rho\downarrow0$. Fix $\rho>0$ small enough that both bounds are positive, and let $\delta_\rho$ be the smaller of the two. By~\eqn{eq:twoshifts}, the shift weights of $M_\rho$ are $3(1-\rho)/4$ and $(1-\rho)/4$. They are nonnegative and sum to $1-\rho<1$, so $M_\rho$ belongs to the positive class~\eqn{eq:positive}. Hence $(M_\rho,\delta_\rho)$ is a strict OZF certificate at the slope bound $k$. Together with Section~\ref{subsec:two_freq}, this proves $k_{\rm{OZF}}(P_r)=1$.

Theorem~\ref{thm:main} also asserts that we can choose a multiplier rational in $\ii\omega$ with all shift weights in~\eqn{eq:positive} equal to zero. The limit $(1-\xi/n)^{-n}\to e^\xi$ suggests replacing each shift factor $e^{\ii a\omega}$ in $M_\rho$, for $a\in\{d_*,-3d_*\}$, by
\begin{equation}
      R_{n,a}(\omega)\coloneqq\left(1-\frac{\ii a\omega}{n}\right)^{-n},
      \qquad n=1,2,\ldots .
\end{equation}
The resulting multiplier is
\begin{equation}
      \widetilde M_n(\omega)\coloneqq 1-(1-\rho)
      \left(\tfrac34 R_{n,d_*}(\omega)+\tfrac14 R_{n,-3d_*}(\omega)\right).
\end{equation}
It is rational in $\ii\omega$ with real coefficients and has no poles on the imaginary axis.

To put $\widetilde M_n$ in the form~\eqn{eq:positive}, we write $R_{n,a}$ as a characteristic function. Let $E_1,\ldots,E_n$ be independent exponential random variables of rate one and let $p_{n,a}$ be the density of $X_{n,a}=\tfrac{a}{n}\sum_{\ell=1}^n E_\ell$. By independence,
\begin{equation}
      \mathbb E[e^{\ii\omega X_{n,a}}]=\left(\int_0^\infty e^{-t}e^{\ii a\omega t/n}\,dt\right)^n=R_{n,a}(\omega).
\end{equation}
To match the sign in~\eqn{eq:positive}, we set $t=-x$ and obtain
\begin{equation}\label{eq:density}
      R_{n,a}(\omega)
      =\int_{\R}p_{n,a}(x)e^{\ii\omega x}\,dx
      =\int_{\R}p_{n,a}(-t)e^{-\ii\omega t}\,dt.
\end{equation}
Thus $\widetilde M_n$ has the form~\eqn{eq:positive} with all shift weights zero and
\begin{equation}
      h_n(t)=(1-\rho)\big(\tfrac{3}{4} p_{n,d_*}(-t)+\tfrac{1}{4} p_{n,-3d_*}(-t)\big).
\end{equation}
Since $t\mapsto p_{n,a}(-t)$ is a probability density for each $a$, we have $h_n\geq0$ and $\norm{h_n}_{L^1}=1-\rho<1$.

It remains to show that $\widetilde M_n$ satisfies~\eqn{eq:strict} for all sufficiently large $n$. Set $u=a\omega/n$, $z=(1-\ii u)^{-1}$, and $v=e^{\ii u}$. By Taylor's theorem with integral remainder, $|z-v|=|z|\,|e^{-\ii u}-(1-\ii u)|\leq u^2/2$. Since $|z|\leq1$ and $|v|=1$, factoring $z^n-v^n$ yields
\begin{equation}
      |R_{n,a}(\omega)-e^{\ii a\omega}|=|z^n-v^n|\leq n|z-v|\leq\frac{a^2\omega^2}{2n}.
\end{equation}
Thus $\widetilde M_n\to M_\rho$ uniformly on bounded frequency intervals.

For each fixed $n$, $|R_{n,a}(\omega)|\to0$ as $|\omega|\to\infty$, whereas $|e^{\ii a\omega}|=1$. Thus $R_{n,a}$ does not converge uniformly to $e^{\ii a\omega}$ on $\R$. We therefore derive a positive lower bound on $\real\left\{\widetilde M_n G_k\right\}$ that holds for all $n$ and all sufficiently large $|\omega|$. Since $|R_{n,a}|\leq1$, we have $\left|1-\widetilde M_n\right|\leq1-\rho$, so $\real\widetilde M_n\geq\rho$ and $\left|\widetilde M_n\right|\leq2$. Since $P_r$ is strictly proper, $G_k(\ii\omega)\to1$ as $|\omega|\to\infty$. Choose $\omega_0>0$ such that $|G_k(\ii\omega)-1|<\rho/4$ for $|\omega|>\omega_0$. For $|\omega|>\omega_0$ and every $n$,
\begin{equation}
      \real\left\{\widetilde M_n G_k\right\} \geq \real\widetilde M_n-\left|\widetilde M_n\right|\,|G_k-1| \geq \rho/2.
\end{equation}
With $\omega_0$ fixed, choose $n$ large enough that $\left|(\widetilde M_n-M_\rho)G_k\right|\leq\delta_\rho/2$ on $[-\omega_0,\omega_0]$. This is possible by uniform convergence and boundedness of $G_k$ on this interval. Since $\real\{M_\rho G_k\}\geq\delta_\rho$, we obtain $\real\left\{\widetilde M_n G_k\right\}\geq\delta_\rho/2$ there. Combining the two bounds gives~\eqn{eq:strict} on $\R$ with $\delta=\min\{\delta_\rho,\rho\}/2>0$.

\section{Ordering Constraints at Four Time Instants} \label{sec:four}
\begin{figure}[t]
\centering
\begin{tikzpicture}[
    x=.118\columnwidth, y=.118\columnwidth,
    every node/.style={font=\footnotesize, inner sep=0pt, outer sep=0pt},
    axis/.style={-{Stealth[length=2.3pt,width=1.7pt]}, draw=black!65, line width=.36pt},
    diagonal/.style={draw=black!60, line width=.36pt, dash pattern=on 1.25pt off 1pt},
    trace/.style={draw=traceblue, line width=.73pt, line join=round},
    markpoint/.style={draw=black, fill=markorange, line width=.35pt},
    declare function={wave(\t,\a)=cos(\t)+\a*cos(3*\t);}
  ]
  \definecolor{traceblue}{RGB}{2,61,129}
  \definecolor{markorange}{RGB}{177,71,10}

  \foreach \panel/\offset/\amp in {a/0/0,b/4.6/0.3}{
    \begin{scope}[shift={(\offset,0)}]
      \draw[diagonal] (-1.12,-1.12) -- (1.12,1.12);
      \draw[diagonal] (-1.12,1.12) -- (1.12,-1.12);
      \draw[axis] (-1.57,0) -- (1.56,0) node[right=1.7pt, text=black] {$p(\tau)$};
      \draw[axis] (0,-1.48) -- (0,1.50) node[above=1.8pt, text=black] {$p(\tau+\pi/2)$};
      \node at (0,-1.72) {(\panel)};

      \draw[trace] plot[domain=0:360,samples=361,variable=\t] ({wave(\t,\amp)},{wave(\t+90,\amp)}) -- cycle;
      \foreach \ang in {0,90,180,270}{
        \filldraw[markpoint] ({wave(\ang,\amp)},{wave(\ang+90,\amp)}) circle[radius=1.35pt];
      }
    \end{scope}
  }

  \begin{scope}[shift={(4.6,0)}]
    \pgfmathsetmacro{\angleB}{180*11/60}
    \coordinate (pointB) at ({wave(\angleB,0.3)},{wave(\angleB+90,0.3)});
    \coordinate (footB) at (pointB |- 0,0);
    \draw[line width=.57pt] (footB) -- (pointB);
    \draw[line width=.28pt] (footB) ++(-.077,0) -- ++(0,-.077) -- ++(.077,0);
    \fill (pointB) circle[radius=1pt] node[left=2.0pt,yshift=1.35pt] {$D_\times$};
  \end{scope}
\end{tikzpicture}
\caption{The blue curves trace $(p(\tau),p(\tau+\pi/2))$ over one period for (a) $p(\tau)=\cos\tau$ and (b) $p(\tau)=\cos\tau+0.3\cos3\tau$. Orange dots mark $\tau\in(\pi/2)\mathbb Z$. The vertical segment in (b) shows the distance $D_\times$ to the nearest axis or diagonal at $\tau=11\pi/60$.}
\label{fig:lines}
\end{figure}
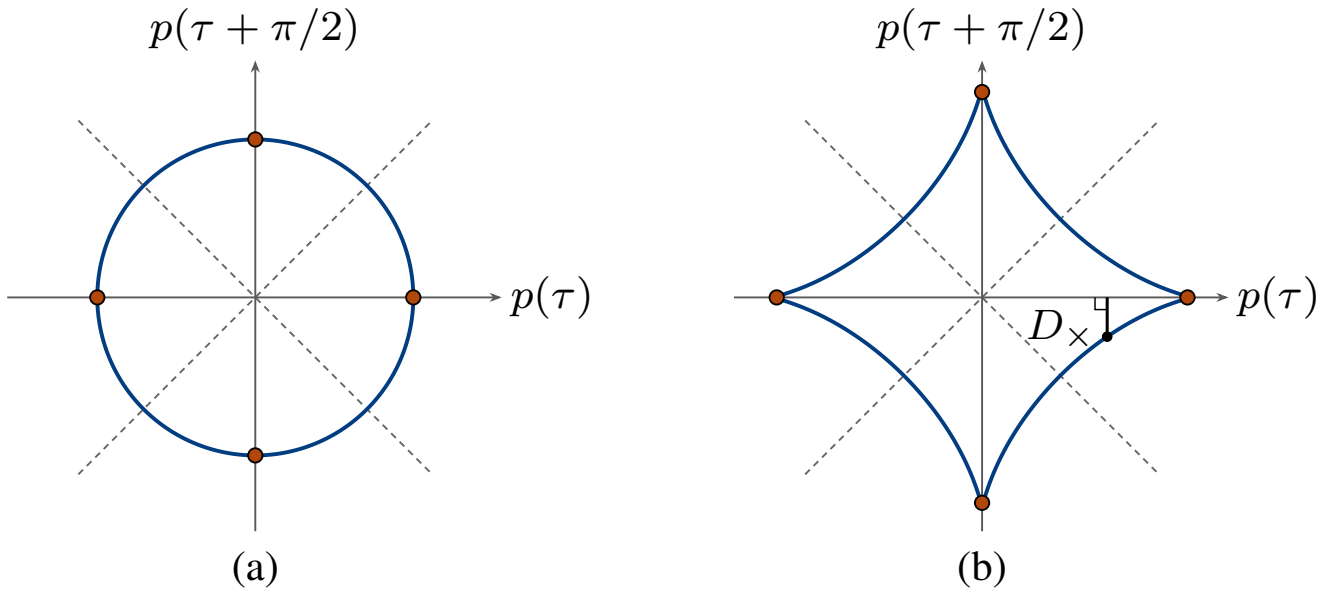
We now turn to absolute stability at the slope bound $k=\kap$, beyond the OZF margin established in Section~\ref{sec:freq}. The proof combines an integral inequality for time shifts with a constraint on the relative order of signal values at four equally spaced times.

Fix $0<r\leq10^{-6}$ and write $P=P_r$. For $1\leq\lambda\leq\kap$, every $\phi\in\F_\lambda$ has the form $\phi=\lambda\psi$ with $\psi\in\F_1$. Eliminating $u$ from~\eqn{eq:loop} with $F=P$ gives
\begin{equation}
      v + \lambda P\psi(v) = r_2 + Pr_1.
\end{equation}
We first seek a lower bound on $\norm{v+\lambda P\psi(v)}$ for arbitrary $v\in L^2(\R)$ and $\psi\in\F_1$. Working on the whole real line allows us to exploit translation invariance of the integral. Here and in Section~\ref{sec:sep}, we use the norm and inner product of real $L^2(\R)$ unless otherwise indicated. In the Fourier domain we use the complex inner product.

To exploit the slope restriction on $\psi$, set
\begin{equation}\label{eq:graph}
      x=\psi(v),\qquad y=v-\psi(v).
\end{equation}
Since $G_\lambda=I+\lambda P$, the residual of the unforced feedback equation is $G_\lambda x+y=v+\lambda P\psi(v)$. Section~\ref{sec:sep} proves that $\norm{G_\lambda x+y}$ is at least a fixed positive multiple of $\norm{x}$. For an $L^2$ solution, this gives an upper bound on $\norm{x}$ in terms of $\norm{r_2+Pr_1}$. Section~\ref{sec:close} transfers the estimate to the half-line and uses continuation in $\lambda$ from $0$ to $\kap$ to show that $L^2$ inputs yield an $L^2$ solution.

Let $\chi(b)=b-\psi(b)$, so that $y=\chi(v)$. By~\eqn{eq:slope}, $\psi$ and $\chi$ are nondecreasing and $1$-Lipschitz. Since both vanish at zero, the Lipschitz bounds imply $x,y\in L^2(\R)$, and monotonicity gives $xy\geq0$ almost everywhere.

We call two vectors $u,z\in\R^m$ \emph{similarly ordered}~\cite{wb68} if $(u_i-u_j)(z_i-z_j)\geq0$ for every $i,j$. For any fixed shifts $a_1,\ldots,a_m\in\R$, the vectors
\begin{equation}
      \big(x(t+a_\ell)\big)_{\ell=1}^m,\qquad
      \big(y(t+a_\ell)\big)_{\ell=1}^m
\end{equation}
are similarly ordered for almost every $t$. Indeed, any permutation that puts the values $v(t+a_\ell)$ in nondecreasing order does the same for both vectors.

Monotonicity also implies that shifting $y$ cannot increase its inner product with $x$. We will use the inequalities
\begin{equation}\label{eq:shift}
      \ip{x}{(I-T_a)y}\geq0\quad(a\in\R),\qquad
      \ip{x}{\M y}\geq0 .
\end{equation}
To prove the first inequality, we seek an upper bound on $x(t)[y(t+a)-y(t)]$ of the form $\Psi(v(t+a))-\Psi(v(t))$. If $\Psi\circ v\in L^1(\R)$, this upper bound integrates to zero by translation invariance. The nondecreasing $1$-Lipschitz function $\chi$ is absolutely continuous on bounded intervals and satisfies $0\leq\chi'\leq1$ almost everywhere. Define
\begin{equation}
      \Psi(b)\coloneqq\int_0^b\psi(\xi)\chi'(\xi)\,d\xi.
\end{equation}
Since $\psi$ is nondecreasing, $\psi(0)=0$, and $|\psi(\xi)|\leq|\xi|$, we have $0\leq\Psi(b)\leq b^2/2$ for all $b\in\R$. Hence $\Psi\circ v\in L^1(\R)$. For all $b,c\in\R$,
\begin{equation}
      \begin{aligned}
            &\Psi(b)-\Psi(c)-\psi(c)[\chi(b)-\chi(c)]\\
            &\qquad=\int_c^b\big(\psi(\xi)-\psi(c)\big)\chi'(\xi)\,d\xi\geq0.
      \end{aligned}
\end{equation}
For $b\geq c$ the integrand is nonnegative. For $b<c$ it is nonpositive and the limits of integration are reversed. Taking $b=v(t+a)$ and $c=v(t)$, we obtain for almost every $t$
\begin{equation}
      x(t)[y(t+a)-y(t)]\leq\Psi(v(t+a))-\Psi(v(t)).
\end{equation}
The left-hand side is integrable by Cauchy--Schwarz, and the right-hand side integrates to zero by translation invariance. This proves the first inequality in~\eqn{eq:shift}. The second follows from~\eqn{eq:twoshifts} by combining the cases $a=d_*$ and $a=-3d_*$ with weights $3/4$ and $1/4$, respectively.

Consider first $\lambda=1$, so that $G_\lambda=G$. By Plancherel's theorem, the second inequality in~\eqn{eq:shift}, and $|\M|\leq2$,
\begin{equation}
      \begin{aligned}
            \int_\R w(\omega)|\widehat x(\omega)|^2\,d\omega&=\ip{x}{\M Gx}\\
            &\leq\ip{x}{\M(Gx+y)}\\
            &\leq 2\norm{x}\,\norm{Gx+y}.
      \end{aligned}
\end{equation}
For $\norm{x}=1$, this estimate gives a lower bound on $\norm{Gx+y}$ equal to half the integral on the left. Since $w$ is continuous and vanishes at $\pm1$, $\pm3$, and all multiples of $4$, this integral can be arbitrarily small for signals with Fourier support concentrated near these zeros. Thus the estimate alone gives no uniform positive lower bound on $\norm{Gx+y}$. It does imply, however, that if the residual is small, then $x$ has little energy in frequency regions where $w$ is bounded away from zero.

A small residual at $\lambda=1$ also means that $y$ is close to $-Gx$ in $L^2$. For $j\in\K=\{-3,-1,1,3\}$,~\eqn{eq:interp} and conjugate symmetry give $-G(\ii j)=1-e^{\ii j d_*}$. Thus $-G$ has the same symbol at these frequencies as the difference operator $I-S$, where $S=T_{d_*}$ and $d_*=\pi/2$.

To apply the ordering constraint, we will compare the values of $x$ and $y$ at four times spaced by $d_*$. We first approximate the contributions from $\U$ to $x(t+\tau)$ and $-(Gx)(t+\tau)$ for a fixed time shift $\tau$.

Let $X_j$ be the component of $x$ in the frequency interval $\U_j$ about $j$, so $\widehat{X_j}=\mathbf1_{\U_j}\widehat x$. Set $X=\sum_{j\in\K}X_j$. Replacing $e^{\ii\omega\tau}$ by $e^{\ii j\tau}$ on each $\U_j$, we approximate $(T_\tau X)(t)$ by
\begin{equation}
      p_t(\tau)\coloneqq\sum\limits_{j\in\K} X_j(t)e^{\ii j\tau}.
\end{equation}
Applying the same substitution to the symbol $-G(\ii\omega)e^{\ii\omega\tau}$ of $-T_\tau G$, we approximate $-(T_\tau GX)(t)$ by
\begin{equation}
      \sum\limits_{j\in\K}(1-e^{\ii j d_*})X_j(t)e^{\ii j\tau} = p_t(\tau)-p_t(\tau+d_*).
\end{equation}
Section~\ref{sec:sep} uses Lemma~\ref{lem:freq} to bound both errors in $L^2$ with respect to $t$. For $\lambda>1$, we also bound the additional term $(G_\lambda-G)x=(\lambda-1)Px$.

Since $x$ is real and $\U_{-j}=-\U_j$, we have $X_{-j}(t)=\overline{X_j(t)}$ for almost every $t$. Fix such a $t$ and write $p=p_t$. This real trigonometric polynomial has only odd harmonics, so $p(\tau+\pi)=-p(\tau)$. Since $4d_*=2\pi$, evaluating the two approximations at $\tau+\ell d_*$ for $\ell=0,1,2,3$ gives the vectors
\begin{equation}
      \begin{aligned}
            U&=(a,b,-a,-b),\\
            V&=(a-b,a+b,b-a,-a-b),
      \end{aligned}
\end{equation}
where $a=p(\tau)$ and $b=p(\tau+d_*)$. With indices taken modulo four starting at zero, $V_j=U_j-U_{j+1}$. These vectors need not be similarly ordered. For example, if $a>b>0$, then $U_0>U_1$ but $V_0=a-b<a+b=V_1$.

In Section~\ref{sec:sep}, we compare $(U,V)$ with the centered vectors obtained from the values of $x$ and $y$ at $t+\tau+\ell d_*$. Subtracting the mean of each vector preserves all pairwise differences, so the centered vectors remain similarly ordered.

To bound the approximation error from below, we therefore estimate the distance from $(U,V)$ to the set of similarly ordered pairs. This distance can vanish for particular offsets $\tau$, for instance when $b=0$. We show that its mean square over one period is bounded below by a positive multiple of the mean square of $p$.

\subsection{Bounding the Distance to Similarly Ordered Pairs}
As we show below, $U$ and $V$ are similarly ordered precisely when $(a,b)$ lies on a coordinate axis or on one of the lines $b=\pm a$ in Fig.~\ref{fig:lines}. The distance from $(a,b)$ to the nearest of these four lines is
\begin{equation}
      D_\times(a,b)=\min\left\{|a|,|b|,\frac{|a-b|}{\sqrt{2}},\frac{|a+b|}{\sqrt{2}}\right\}.
\end{equation}
\begin{lemma}\phantomsection\label{lem:order}
For $a,b\in\R$, let $U=(a,b,-a,-b)$ and $V_j=U_j-U_{j+1}$ for $j=0,1,2,3$, with $U_4=U_0$. For every similarly ordered pair $\tilde u,\tilde z\in\R^4$,
\begin{equation}\label{eq:order}
      \sum\limits_{j=0}^3\big[(\tilde u_j-U_j)^2+(\tilde z_j-V_j)^2\big]\geq 2D_\times(a,b)^2.
\end{equation}
\end{lemma}
\begin{proof}
Applying the same cyclic shift to the entries of $U,V,\tilde u,\tilde z$ preserves the ordering constraint and the sum in~\eqn{eq:order}. Shifting one place to the left sends $(a,b)$ to $(b,-a)$. This rotation preserves $D_\times$, so we may assume $a,b\geq0$. Then
\begin{equation}
      2D_\times(a,b)^2=\min\{2a^2,2b^2,(a-b)^2\}.
\end{equation}
Let $E_j=(\tilde u_j-U_j)^2+(\tilde z_j-V_j)^2$. Suppose $U_i>U_j$ and $V_i<V_j$. Since $\tilde u$ and $\tilde z$ are similarly ordered, either $\tilde u_i\leq\tilde u_j$ or $\tilde z_i\geq\tilde z_j$. In the first case,
\begin{equation}
      U_i-U_j\leq|U_i-\tilde u_i|+|U_j-\tilde u_j|\leq\sqrt{2(E_i+E_j)}.
\end{equation}
The second case gives the same bound for $V_j-V_i$. Thus
\begin{equation}
      E_i+E_j\geq\tfrac12\min\{(U_i-U_j)^2,(V_j-V_i)^2\}.
\end{equation}

If $a>b>0$, we have $U_i-U_j=a-b$ and $V_j-V_i=2b$ for both $(i,j)=(0,1)$ and $(i,j)=(3,2)$. The pairs are disjoint, so adding the bounds gives
\begin{equation}
      \sum\limits_{j=0}^3 E_j\geq\min\{(a-b)^2,4b^2\}\geq 2D_\times(a,b)^2.
\end{equation}
If $b>a>0$, then $U_0-U_2=2a$ and $V_2-V_0=2(b-a)$. Thus $(0,2)$ alone gives
\begin{equation}
      E_0+E_2\geq 2\min\{a^2,(b-a)^2\}\geq 2D_\times(a,b)^2.
\end{equation}

In the remaining cases $D_\times(a,b)=0$, so~\eqn{eq:order} is immediate. Here $U$ and $V$ are themselves similarly ordered. Indeed, $V=(a,a,-a,-a)$ if $b=0$ and $V=(0,2a,0,-2a)$ if $a=b$. A cyclic shift reduces the case $a=0$ to $b=0$.
\end{proof}
\subsection{Averaging over the Sampling Offset}
In Fig.~\ref{fig:lines}, the marked points lie on the coordinate axes. Thus the lower bound in~\eqn{eq:order} vanishes for both curves at $\tau\in(\pi/2)\mathbb Z$. We therefore average $D_\times(p(\tau),p(\tau+d_*))^2$ over one period in $\tau$, keeping the spacing $d_*=\pi/2$ fixed.

Write $\avg f=(2\pi)^{-1}\int_{-\pi}^\pi f(\tau)\,d\tau$.
\begin{lemma}\phantomsection\label{lem:harm}
Let $p(\tau)=\sum\limits_{j\in\K}a_j e^{\ii j\tau}$ be real-valued. Set $H=2\sum\limits_{j\in\K}|a_j|^2$, the mean of $p(\tau)^2+p(\tau+d_*)^2$. Then
\begin{equation}\label{eq:harm}
      \avg D_\times\big(p(\tau),p(\tau+d_*)\big)^2\geq H/10240.
\end{equation}
\end{lemma}
\begin{proof}
If $H=0$, then $p\equiv0$ and~\eqn{eq:harm} holds with equality. Assume $H>0$. Set $a=p(\tau)$, $b=p(\tau+d_*)$, and $z=a+\ii b$. The coefficient of $e^{\ii j\tau}$ in $z$ is $(1+\ii e^{\ii j d_*})a_j$. It vanishes for $j=1,-3$, leaving
\begin{equation}
      z=Ae^{-\ii\tau}+Be^{3\ii\tau},\qquad A=2a_{-1},\quad B=2a_3.
\end{equation}
Since $p$ is real, $a_{-j}=\overline{a_j}$. Hence $H=|A|^2+|B|^2=\avg|z|^2$ by Parseval's identity.

To bound $D_\times(a,b)$ from below, we use $\imag(z^4)=4ab(a^2-b^2)$. It vanishes precisely on the four lines and has a finite Fourier series in $\tau$. For $z\neq0$, write $\arg z=\ell\pi/4+\beta$ with $\ell\in\mathbb Z$ and $|\beta|\leq\pi/8$. Then $|\beta|$ is the angle between $z$ and the nearest of the four lines, so
\begin{equation}
      D_\times(a,b)=|z|\,|\sin\beta|,\qquad |\imag(z^4)|=|z|^4|\sin(4\beta)|.
\end{equation}
Using $|\sin(4\beta)|\leq4|\sin\beta|$ and $|z|^2\leq (|A|+|B|)^2\leq2H$, we obtain
\begin{equation}
      |\imag(z^4)|^2\leq16|z|^6D_\times(a,b)^2\leq128H^3D_\times(a,b)^2.
\end{equation}
This bound also holds at $z=0$. It therefore suffices to show that $\avg|\imag(z^4)|^2\geq H^4/80$.

Let $c_n$ be the coefficient of $e^{\ii n\tau}$ in $\imag(z^4)$. In the binomial expansion of $z^4$, only the term $A^4e^{-4\ii\tau}$ has negative frequency. Comparing coefficients in $2\ii\imag(z^4)=z^4-\overline{z^4}$ gives
\begin{equation}
      2\ii c_4=6A^2B^2-\overline A^4,\quad 2\ii c_8=4AB^3,\quad 2\ii c_{12}=B^4.
\end{equation}
Since $\imag(z^4)$ is real, $c_{-n}=\overline{c_n}$. Omitting $|c_0|^2$ from Parseval's identity gives
\begin{equation}
      \begin{aligned}
            \avg|\imag(z^4)|^2&\geq2\big(|c_4|^2+|c_8|^2+|c_{12}|^2\big)\\
            &=\tfrac12\left|6A^2B^2-\overline A^4\right|^2\\
            &\quad+8|A|^2|B|^6+\tfrac12|B|^8.
      \end{aligned}
\end{equation}
Set $\rho=|B|^2/H$, so $|A|^2/H=1-\rho$. To allow for cancellation in $c_4$, we use the reverse triangle inequality,
\begin{equation}
      \frac{\left|6A^2B^2-\overline A^4\right|}{H^2}\geq (1-\rho)|6\rho-(1-\rho)|.
\end{equation}
Thus $\avg|\imag(z^4)|^2\geq H^4L(\rho)$, where
\begin{equation}
      L(\rho)=\tfrac12(1-\rho)^2(1-7\rho)^2+8(1-\rho)\rho^3+\tfrac12\rho^4.
\end{equation}

We claim that $L\geq1/80$ on $[0,1]$. Indeed, $8(1-\rho)\rho^3\geq1/16$ on $[1/4,1/2]$ and $\rho^4/2\geq1/32$ on $[1/2,1]$.

On $[0,1/4]$, the first term vanishes at $1/7$ and the other two vanish at zero, so we bound their sum. Here $L''(\rho)=204\rho^2-288\rho+78\geq18$. By convexity, the tangent line at $\rho=2/15$ gives
\begin{equation}
      L(\rho)\geq\frac{611}{33750}+\frac{4\rho}{3375}>\frac{1}{80}.
\end{equation}
With $L(\rho)\geq1/80$, averaging the pointwise upper bound yields
\begin{equation}
      \frac{H^4}{80}\leq\avg|\imag(z^4)|^2\leq128H^3\avg D_\times(a,b)^2.
\end{equation}
Dividing by $128H^3$ proves~\eqn{eq:harm}.
\end{proof}
\section{A Lower Bound on the Residual of the Feedback Equation} \label{sec:sep}
Fix $0<r\leq10^{-6}$ and set $P=P_r$. For a solution of~\eqn{eq:loop} with $F=P$ and $\phi=\lambda\psi$, the residual $G_\lambda x+y=v+\lambda P\psi(v)$ of the unforced feedback equation equals $r_2+Pr_1$. We now bound the $L^2(\R)$ norm of this residual from below for arbitrary $v\in L^2(\R)$. Section~\ref{sec:close} uses this estimate to obtain a gain bound on the half-line.
\begin{proposition}\phantomsection\label{prop:sep}
Let $x,y$ be given by~\eqn{eq:graph} with $v\in L^2(\R)$ and $\psi\in\F_1$. Then for every $1\leq\lambda\leq\kap$,
\begin{equation}\label{eq:sep}
      \norm{G_\lambda x+y}\geq10^{-8}\norm{x}.
\end{equation}
\end{proposition}
\begin{proof}
The case $x=0$ is immediate. For $a=\norm{x}>0$, the map $\psi_a(b)=\psi(ab)/a$ still belongs to $\F_1$ by~\eqn{eq:slope}. Since $\psi_a(v/a)=x/a$, the pair $(x/a,y/a)$ satisfies~\eqn{eq:graph} with $v/a$ and $\psi_a$. Both sides of~\eqn{eq:sep} scale by $1/a$, so we may assume $\norm{x}=1$. Suppose, for a contradiction, that
\begin{equation}\label{eq:small_residual}
      e=G_\lambda x+y,\qquad \norm{e}\leq10^{-8}.
\end{equation}

Evaluating $x$ and $y$ at the four times $t+\tau+\ell d_*$, $\ell=0,1,2,3$, gives two vectors in $\R^4$. We center each vector by subtracting the mean of its entries. Steps~1--4 use~\eqn{eq:small_residual} to bound the $L^2$ error in approximating the centered vectors by $U,V$ from Section~\ref{sec:four}. This bound holds for every offset $\tau\in[-\pi,\pi]$. Since the centered vectors remain similarly ordered, Step~5 uses Lemmas~\ref{lem:order} and~\ref{lem:harm} to show that the error exceeds this bound for some $\tau$.

\emph{Step 1. Bounding the weighted energy of $x$.}
We extend the estimate for $\lambda=1$ in Section~\ref{sec:four} by treating $\U$ and its complement separately. Recall that $\widehat{X_j}=\mathbf{1}_{\U_j}\widehat x$ for $j\in\K$. Set
\begin{equation}
      X=\sum\limits_{j\in\K}X_j,\qquad Z=x-X,\qquad \xi=\norm{X}.
\end{equation}
Since $x$ is real and $\U_{-j}=-\U_j$, conjugate symmetry gives $X_{-j}(t)=\overline{X_j(t)}$ for all $j\in\K$ at almost every $t$. Thus $X$ and $Z$ are real-valued. Since $\widehat X$ vanishes outside $\U$ and $\widehat Z$ vanishes on $\U$, orthogonality gives $\xi^2+\norm Z^2=\norm x^2=1$.

For $f\in L^2(\R)$, define $B_f\geq0$ by
\begin{equation}
      B_f^2=\int_{\R}w(\omega)|\widehat f(\omega)|^2\,d\omega.
\end{equation}
The weight $w=\real\{\M G\}$ is bounded and is nonnegative by Lemma~\ref{lem:freq}. Set $B=B_x$, so $B^2=B_X^2+B_Z^2$.

Taking real parts in Plancherel's identity yields $B^2=\ip{x}{\M Gx}$. Substituting $G_\lambda=\lambda G-(\lambda-1)I$ into $e=G_\lambda x+y$ gives
\begin{equation}\label{eq:residual_energy}
      \begin{aligned}
            \lambda B^2&=\ip{x}{\M e}-\ip{x}{\M y}+(\lambda-1)\ip{x}{\M x}\\
            &\leq 2\cdot10^{-8}+(\lambda-1)\ip{x}{\M x}.
      \end{aligned}
\end{equation}
Indeed, $\ip{x}{\M y}\geq0$ by~\eqn{eq:shift}, and $|\M|\leq2$ gives $|\ip{x}{\M e}|\leq2\norm{x}\norm{e}$. For $m=\real\M$, Plancherel's theorem gives
\begin{equation}
      \begin{aligned}
            \ip{x}{\M x}&=\int_{\U}m|\widehat X|^2\,d\omega+\int_{\R\setminus\U}m|\widehat Z|^2\,d\omega\\
            &\leq 1.01\xi^2+B_Z^2/0.97.
      \end{aligned}
\end{equation}
Here $m\leq1.01$ on $\U$ and $m\leq w/0.97$ outside $\U$ by Lemma~\ref{lem:freq}. Using $0\leq\lambda-1\leq10^{-5}$ and $B_Z^2\leq B^2$ in~\eqn{eq:residual_energy}, we obtain
\begin{equation}
      \left(1-\frac{10^{-5}}{0.97}\right)B^2\leq 2\cdot10^{-8}+1.01\cdot10^{-5}\xi^2.
\end{equation}
Taking square roots and using $\sqrt{a+b}\leq\sqrt a+\sqrt b$ and $\xi\leq1$ gives
\begin{equation}\label{eq:small}
      B\leq0.0032\xi+0.00015\leq0.00335.
\end{equation}

Although~\eqn{eq:small} gives $B_Z\leq0.00335$, this estimate alone does not imply that $\norm Z$ is small. Since $w$ is continuous and vanishes on $4\mathbb Z$, the integral defining $B_Z^2$ gives little weight to frequencies near these zeros. In Step~4, we use $B_Z$ to bound the $L^2$ norms of the centered vectors formed from $Z$ and $GZ$.

\emph{Step 2. Approximating $T_\theta X$ and $-T_\theta GX$.}
We write $y=-Gx+e-(\lambda-1)Px$. Step~3 will bound $\norm{y+Gx}$. As in Section~\ref{sec:four}, we replace the Fourier symbols of $T_\theta$ and $-T_\theta G$ on each $\U_j$ by their values at $j$. Applied to $X$, these approximations give
\begin{equation}
      \begin{aligned}
            \widetilde x_\theta(t)&=p_t(\theta)=\sum\limits_{j\in\K}X_j(t)e^{\ii j\theta},\\
            \widetilde y_\theta(t)&=p_t(\theta)-p_t(\theta+d_*)\\
            &=\sum\limits_{j\in\K}m_j X_j(t)e^{\ii j\theta},
      \end{aligned}
\end{equation}
where $m_j=1-e^{\ii j d_*}=-G(\ii j)$. For almost every $t$, conjugate symmetry makes $p_t(\theta)$ real for all $\theta$. For $\tau\in[-\pi,\pi]$, the four shifts $\theta=\tau+\ell d_*$, $\ell=0,1,2,3$, satisfy $|\theta|\leq5\pi/2<8$. We claim that for every $|\theta|\leq8$,
\begin{equation}\label{eq:approx}
      \begin{aligned}
            \norm{T_\theta X-\widetilde x_\theta}&\leq0.07 B_X,\\
            \norm{-T_\theta GX-\widetilde y_\theta}&\leq2.4 B_X.
      \end{aligned}
\end{equation}

On each $\U_j$, the Fourier transforms of the two differences in~\eqn{eq:approx} are $\delta_x\widehat X_j$ and $\delta_y\widehat X_j$ almost everywhere, where
\begin{equation}
      \begin{aligned}
            \delta_x&=e^{\ii\omega\theta}-e^{\ii j\theta},\\
            \delta_y&=-G(\ii\omega)e^{\ii\omega\theta}-m_j e^{\ii j\theta}.
      \end{aligned}
\end{equation}
Since $B_X^2$ is the integral of $w|\widehat X|^2$, we seek bounds on $|\delta_x|$ and $|\delta_y|$ proportional to $\sqrt w$. Lemma~\ref{lem:freq} gives $w|D|^2\geq0.97q^2$ on $\U_j$, so it suffices to bound $|D\delta_x|$ and $|D\delta_y|$ by multiples of $|q|$. Since $G=N/D$, we can express the second error in terms of the first,
\begin{equation}\label{eq:delta_y}
      D\delta_y=-N\delta_x-(N+m_jD)e^{\ii j\theta}.
\end{equation}

For $\nu=\omega-j$, we have $|\delta_x|\leq|\theta\nu|\leq8|\nu|$. By~\eqn{eq:data} and the bounds $|D_1|,|N_1|\leq100$ in the proof of Lemma~\ref{lem:freq},
\begin{equation}
      \begin{aligned}
            \max\{|D\delta_x|,|N\delta_x|\}&\leq8(|q|+100\varepsilon)|\nu|\\
            &\leq8(1/128+100\varepsilon/15)|q|\\
            &\leq0.063|q|.
      \end{aligned}
\end{equation}
Here we used $|\nu|\leq1/128$, $15|\nu|\leq|q|$ from~\eqn{eq:qbound}, and $\varepsilon<3\cdot10^{-6}$.

For the second term in~\eqn{eq:delta_y}, write
\begin{equation}
      N+m_jD=(1+m_j)q+\varepsilon(N_1+m_jD_1).
\end{equation}
Since $G(\ii j)=-m_j$ and $q(j)=0$, we have $N_1(\ii j)+m_jD_1(\ii j)=0$. On $\U_j$ the frequency derivatives of $N_1$ and $D_1$ have modulus at most $100$ by the proof of Lemma~\ref{lem:freq}. Integrating these derivatives from $j$ to $\omega$ and using $|m_j|=\sqrt2$ gives
\begin{equation}
      |N_1+m_jD_1|\leq100(1+\sqrt2)|\nu|.
\end{equation}
Since $|1+m_j|=\sqrt5$ and $|\nu|\leq |q|/15$, we obtain
\begin{equation}
      \begin{aligned}
            |D\delta_y|&\leq |N\delta_x|+|N+m_jD|\\
            &\leq\left(0.063+\sqrt5+\frac{100\varepsilon(1+\sqrt2)}{15}\right)|q|\\
            &\leq2.31|q|.
      \end{aligned}
\end{equation}

Dividing by $|D|$ and using $|q|/|D|\leq\sqrt{w/0.97}$ yields $|\delta_x|\leq0.07\sqrt w$ and $|\delta_y|\leq2.4\sqrt w$. Since the intervals are disjoint, Plancherel's theorem gives
\begin{equation}
      \begin{aligned}
            \norm{T_\theta X-\widetilde x_\theta}^2&=\sum\limits_{j\in\K}\int_{\U_j}|\delta_x|^2|\widehat X_j|^2\,d\omega\\
            &\leq0.07^2 B_X^2.
      \end{aligned}
\end{equation}
The same argument with $\delta_y$ gives the second bound in~\eqn{eq:approx}.

\emph{Step 3. A lower bound on the energy in the four intervals.}
We show that $\xi>0.65$ by comparing two bounds on $\ip{x}{Gx}$. Set $\alpha=\norm{Gx+y}$. Since $xy\geq0$ almost everywhere and $\norm x=1$,
\begin{equation}\label{eq:Gx_upper}
      \ip{x}{Gx}=\ip{x}{Gx+y}-\ip{x}{y}\leq\alpha.
\end{equation}
Outside $\U$, Lemma~\ref{lem:freq} gives $|G-1|\leq0.02$, so $\real G\geq0.98$. If $\xi$ were small, most of the energy of $x$ would lie outside $\U$, making $\ip{x}{Gx}$ too large to satisfy~\eqn{eq:Gx_upper}. We also need a bound on $\norm{Px}$ to estimate $\alpha$, since $Gx+y=e-(\lambda-1)Px$.

At $\theta=0$,~\eqn{eq:approx} gives $\norm{GX+\widetilde y_0}\leq2.4B_X$, where $\widetilde y_0=\sum_{j\in\K}m_jX_j$. Since the $X_j$ are mutually orthogonal, $\real m_j=1$, and $|1+m_j|=\sqrt5$,
\begin{equation}
      \begin{aligned}
            \ip{X}{\widetilde y_0}&=\sum\limits_{j\in\K}(\real m_j)\norm{X_j}^2=\xi^2,\\
            \norm{X+\widetilde y_0}^2&=\sum\limits_{j\in\K}|1+m_j|^2\norm{X_j}^2=5\xi^2.
      \end{aligned}
\end{equation}
Applying Cauchy--Schwarz to $\ip{X}{GX+\widetilde y_0}$ and the triangle inequality to $PX=(GX+\widetilde y_0)-(X+\widetilde y_0)$ gives
\begin{equation}
      \begin{aligned}
            \big|\ip{X}{GX}+\xi^2\big|&\leq2.4B_X\xi,\\
            \norm{PX}&\leq\sqrt5\,\xi+2.4B_X.
      \end{aligned}
\end{equation}

Since $\widehat Z$ vanishes on $\U$, the bounds on $G$ outside $\U$ give $\norm{PZ}\leq0.02\norm Z$ and $\ip{Z}{GZ}\geq0.98\norm Z^2$. Since $G$ acts by multiplication in the Fourier domain, $\ip{X}{GZ}=\ip{Z}{GX}=0$. Using $\norm Z^2=1-\xi^2$, $B_X\leq B$, and~\eqn{eq:small}, we obtain
\begin{equation}\label{eq:Gx_lower}
      \begin{aligned}
            \ip{x}{Gx}&\geq-\xi^2-2.4B\xi+0.98(1-\xi^2),\\
            \norm{Px}&\leq\sqrt5\,\xi+2.4B+0.02<2.3.
      \end{aligned}
\end{equation}
By~\eqn{eq:small_residual},~\eqn{eq:Gx_lower}, and $0\leq\lambda-1\leq10^{-5}$,
\begin{equation}
      \alpha\leq\norm e+10^{-5}\norm{Px}<0.000024.
\end{equation}
If $\xi\leq0.65$, substituting this bound and $B\leq0.00335$ into~\eqn{eq:Gx_lower} gives $\ip{x}{Gx}>0.13$, contradicting~\eqn{eq:Gx_upper}. Hence $\xi>0.65$.

\emph{Step 4. An upper bound on the error for every offset.}
Fix $\tau\in[-\pi,\pi]$ and set $\theta_\ell=\tau+\ell d_*$ for $\ell=0,1,2,3$. Let $\mathcal T_\tau f=(T_{\theta_\ell}f)_{\ell=0}^3$. The orthogonal projection $\Pi=I-\mathbf1\mathbf1^\top/4$, with $\mathbf1=(1,1,1,1)^\top$, subtracts the mean of the four entries at each $t$. We compare $\Pi\mathcal T_\tau x$ and $\Pi\mathcal T_\tau y$ with the vectors $U$ and $V$ from Section~\ref{sec:four}, now viewed as functions of $t$ for fixed $\tau$. In the notation of Step~2,
\begin{equation}
      U=(\widetilde x_{\theta_\ell})_{\ell=0}^3,\qquad V=(\widetilde y_{\theta_\ell})_{\ell=0}^3.
\end{equation}
Since $p_t(\theta+\pi)=-p_t(\theta)$, both vectors already have mean zero. Define
\begin{equation}\label{eq:E}
      E(\tau)=\norm{\big(\Pi\mathcal T_\tau x-U,\Pi\mathcal T_\tau y-V\big)},
\end{equation}
where the norm is taken in $L^2(\R;\R^8)$ with respect to $t$.

First replace $y$ by $-Gx$ in~\eqn{eq:E}. Each $T_{\theta_\ell}$ preserves the $L^2$ norm, so $\norm{\mathcal T_\tau(y+Gx)}=2\alpha$. The change in the second vector therefore has norm $\norm{\Pi\mathcal T_\tau(y+Gx)}\leq2\alpha$. Using $x=X+Z$, we write the resulting error vector as $R_X+R_Z$, where
\begin{equation}
      \begin{aligned}
            R_X&=(\Pi\mathcal T_\tau X-U,-\Pi\mathcal T_\tau GX-V),\\
            R_Z&=(\Pi\mathcal T_\tau Z,-\Pi\mathcal T_\tau GZ).
      \end{aligned}
\end{equation}
Since $\Pi U=U$, $\Pi V=V$, and $|\theta_\ell|<8$, summing the squared bounds in~\eqn{eq:approx} over the four shifts gives
\begin{equation}
      \norm{R_X}^2\leq4(0.07^2+2.4^2)B_X^2\leq(5.3B_X)^2.
\end{equation}

To bound $\norm{R_Z}$ in terms of $B_Z$, we examine how subtracting the mean affects frequencies near $4\mathbb Z$. Set $\beta=\omega d_*$ and $s_\beta=(e^{\ii\ell\beta})_{\ell=0}^3$. The time-shift formula gives $\widehat{\Pi\mathcal T_\tau f}(\omega)=e^{\ii\omega\tau}(\Pi s_\beta)\widehat f(\omega)$. At $\omega\in4\mathbb Z$, we have $s_\beta=\mathbf1$ and hence $\Pi s_\beta=0$.

To estimate $\norm{\Pi s_\beta}_{\mathbb C^4}$ near these frequencies, let $c=\cos\beta$. The two factors in $\mathbf1^\top s_\beta=(1+e^{\ii\beta})(1+e^{2\ii\beta})$ have squared moduli $2(1+c)$ and $4c^2$, respectively. Recall that $m=1-c^3$. Since $\Pi$ projects orthogonally onto $\mathbf1^\perp$ and $\norm{s_\beta}_{\mathbb C^4}^2=4$, we obtain
\begin{equation}\label{eq:center}
      \begin{aligned}
            \norm{\Pi s_\beta}_{\mathbb C^4}^2&=\norm{s_\beta}_{\mathbb C^4}^2-\tfrac14\left|\mathbf1^\top s_\beta\right|^2\\
            &=4-\tfrac14\cdot 2(1+c)\cdot 4c^2\\
            &=4-2c^2-2c^3\\
            &=4m-2c^2(1-c)\leq4m.
      \end{aligned}
\end{equation}
Outside $\U$, Lemma~\ref{lem:freq} gives $|G|\leq1.02$ and $m\leq w/0.97$. Thus Plancherel's theorem and~\eqn{eq:center} yield
\begin{equation}
      \begin{aligned}
            \norm{R_Z}^2&=\int_{\R\setminus\U}\norm{\Pi s_\beta}_{\mathbb C^4}^2(1+|G|^2)|\widehat Z|^2\,d\omega\\
            &\leq\frac{4(1+1.02^2)}{0.97}B_Z^2\leq(5.3B_Z)^2.
      \end{aligned}
\end{equation}

Each entry of $U$ and $V$ is a linear combination of the $X_j$. Hence $\widehat{R_X}$ vanishes outside $\U$, whereas $\widehat{R_Z}$ vanishes on $\U$. The errors $R_X$ and $R_Z$ are therefore orthogonal. Using $B_X^2+B_Z^2=B^2$ and the triangle inequality for the change in $y$, we obtain
\begin{equation}\label{eq:up}
      \begin{aligned}
            E(\tau)&\leq2\alpha+\sqrt{\norm{R_X}^2+\norm{R_Z}^2}\\
            &\leq2\alpha+5.3B<0.0184\,\xi.
      \end{aligned}
\end{equation}
For the last inequality, use~\eqn{eq:small}, $\alpha<0.000024$, and $\xi>0.65$ to obtain
\begin{equation}
      \begin{aligned}
            \frac{2\alpha+5.3B}{\xi}&\leq5.3\cdot0.0032+\frac{2\alpha+5.3\cdot0.00015}{\xi}\\
            &<0.01696+\frac{0.000843}{0.65}<0.0184.
      \end{aligned}
\end{equation}

\emph{Step 5. A lower bound on the error for one offset.}
Fix $\tau\in[-\pi,\pi]$. As shown in Section~\ref{sec:four}, the vectors $(\mathcal T_\tau x)(t)$ and $(\mathcal T_\tau y)(t)$ are similarly ordered for almost every $t$. Subtracting their respective means preserves all pairwise differences, so the centered vectors $(\Pi\mathcal T_\tau x)(t)$ and $(\Pi\mathcal T_\tau y)(t)$ remain similarly ordered. For each such $t$, set $a=p_t(\tau)$ and $b=p_t(\tau+d_*)$. Then $U(t)=(a,b,-a,-b)$ and $V_\ell(t)=U_\ell(t)-U_{\ell+1}(t)$ with $U_4=U_0$. Applying Lemma~\ref{lem:order} to the centered vectors of $x$ and $y$ and integrating over $t$ gives
\begin{equation}\label{eq:offset_distance}
      \begin{aligned}
            E(\tau)^2&\geq2\mathcal D(\tau),\\
            \mathcal D(\tau)&\coloneqq\int_{\R}D_\times\big(p_t(\tau),p_t(\tau+d_*)\big)^2\,dt.
      \end{aligned}
\end{equation}

For fixed $t$, the distance $D_\times(p_t(\tau),p_t(\tau+d_*))$ may vanish for some $\tau$. We average $\mathcal D(\tau)$ over $\tau$ to find a single offset for which the lower bound in~\eqn{eq:offset_distance} contradicts~\eqn{eq:up}. The integrand $D_\times(p_t(\tau),p_t(\tau+d_*))^2$ is nonnegative and jointly measurable in $(t,\tau)$. Applying Tonelli's theorem to interchange the average and the integral, and then applying Lemma~\ref{lem:harm} to $p_t$ for almost every $t$, we obtain
\begin{equation}
      \begin{aligned}
            \avg\mathcal D(\tau)&=\int_{\R}\avg D_\times\big(p_t(\tau),p_t(\tau+d_*)\big)^2\,dt\\
            &\geq\frac{1}{10240}\int_{\R}2\sum\limits_{j\in\K}|X_j(t)|^2\,dt
            =\frac{\xi^2}{5120}.
      \end{aligned}
\end{equation}
Hence some $\tau_*\in[-\pi,\pi]$ satisfies $\mathcal D(\tau_*)\geq\xi^2/5120$. For this offset,~\eqn{eq:offset_distance} yields
\begin{equation}\label{eq:lower}
      E(\tau_*)^2\geq2\mathcal D(\tau_*)\geq\xi^2/2560.
\end{equation}
Since $\xi>0$ and $0.0184^2<1/2560$, this contradicts~\eqn{eq:up} and proves~\eqn{eq:sep}.
\end{proof}
\section{Closed-Loop Stability and Robustness} \label{sec:close}
Fix $0<r\leq10^{-6}$ and set $P=P_r$. We prove absolute stability at $k=\kap$ for $P$ and nearby plants. Consider any real finite-dimensional SISO realization $F(s)=d_F+C(sI-A)^{-1}B$ with $A$ Hurwitz. We allow arbitrary order and direct feedthrough. With $\eta$ as in Lemma~\ref{lem:two_freq_robust}, assume
\begin{equation} \label{eq:radius}
      \norm{F-P_r}_\infty\leq\eta.
\end{equation}
\subsection{A Residual Bound for Perturbed Plants}
We extend Proposition~\ref{prop:sep} to plants satisfying~\eqn{eq:radius} and then transfer the bound to the half-line. Set
\begin{equation}\label{eq:slack}
      p=\norm P_\infty+\eta,\qquad \Delta=5\cdot10^{-9}.
\end{equation}
By~\eqn{eq:radius}, $\norm F_\infty\leq p$. Since $P$ is strictly proper, $F(\ii\omega)-P(\ii\omega)\to d_F$ as $|\omega|\to\infty$, so $|d_F|\leq\eta$.

For $v\in L^2(\R)$ and $\psi\in\F_1$, define $x,y$ by~\eqn{eq:graph}. Replacing $P$ by $F$ changes the residual by $\lambda(F-P)x$. By~\eqn{eq:radius} and Plancherel's theorem, $\norm{(F-P)x}\leq\eta\norm{x}$. Thus, for $1\leq\lambda\leq\kap$, the triangle inequality and~\eqn{eq:sep} give
\begin{equation}\label{eq:ballsep}
      \begin{aligned}
            \norm{(I+\lambda F)x+y}&\geq\norm{G_\lambda x+y}-\lambda\eta\norm{x}\\
            &\geq(10^{-8}-\kap\eta)\norm{x}\\
            &\geq\Delta\norm{x}.
      \end{aligned}
\end{equation}

For $v\in L^2([0,\infty))$, extend $v$ by zero to negative times. Since $\psi(0)=0$ and $F$ is causal with zero initial state, this also extends $x$, $y$, and $Fx$ by zero. Thus~\eqn{eq:ballsep} holds on the half-line.

For each $\phi\in\F_{\kap}$, we next establish well-posedness of~\eqn{eq:loop} and show that $v\in L^2$ whenever $r_1,r_2\in L^2$.

\subsection{Well-Posedness of the Feedback Loop} \label{subsec:wellposed}
In the next subsection, we start with zero feedback gain, for which $v=d$, and increase the gain in steps to $\kap$. We therefore consider
\begin{equation}\label{eq:family}
      v=d-\lambda Fx,\qquad x=\psi(v),\qquad 0\leq\lambda\leq\kap,
\end{equation}
for arbitrary $d\in L^2_e$ and $\psi\in\F_1$. Here and through Section~\ref{subsec:linear_margin}, unsubscripted signal norms refer to $L^2([0,\infty))$.

Fix $T>0$. By~\eqn{eq:action} and $|\psi(b)|\leq|b|$, the map $x\mapsto\psi(d-\lambda Fx)$ takes $L^2([0,T])$ into itself. To make this map a contraction, let $B_0\geq\sup\limits_{t\geq0}|g(t)|$, set $\beta=1+4B_0$, and write $f_\beta(t)=e^{-\beta t}f(t)$. The weighted norm $\norm{f_\beta}_T$ is equivalent to $\norm f_T$ since $e^{-\beta T}\leq e^{-\beta t}\leq1$ on $[0,T]$.

Extending $x_\beta$ by zero and using $e^{-\beta t}=e^{-\beta(t-s)}e^{-\beta s}$ in~\eqn{eq:action}, we obtain $(Fx)_\beta=d_Fx_\beta+g_\beta\ast x_\beta$ on $[0,T]$. Young's convolution inequality and $\norm{g_\beta}_{L^1(\R)}\leq B_0/\beta$ give $\norm{(Fx)_\beta}_T\leq(|d_F|+B_0/\beta)\norm{x_\beta}_T$. Since $\psi$ is $1$-Lipschitz, applying this bound to $x_1-x_2$ gives a contraction factor of at most
\begin{equation}
      \kap\big(|d_F|+B_0/\beta\big)<\kap(\eta+1/4)<1.
\end{equation}

By Banach's fixed-point theorem,~\eqn{eq:family} has a unique solution on $[0,T]$. Since $F$ is causal, restricting a solution to a shorter interval gives a solution there. By uniqueness, the solutions agree on overlaps and define a single pair $(x,v)\in L^2_e\times L^2_e$. Its values on $[0,T]$ depend only on $d$ on that interval.

For $\lambda=\kap$, $\psi=\phi/\kap$, and $d=r_2+Fr_1$, setting $u=r_1-\kap x$ recovers the unique solution of~\eqn{eq:loop}. Since $d$ depends causally on $r_1,r_2$, the loop is well-posed on $L^2_e$.

\subsection{A Uniform \texorpdfstring{$L^2$}{L2}-Gain Bound}
Fix $\psi\in\F_1$ and write $L^2=L^2([0,\infty))$. For $d\in L^2$, suppose first that the solution of~\eqn{eq:family} satisfies $x\in L^2$. Then $v=d-\lambda Fx\in L^2$. For $1\leq\lambda\leq\kap$, applying~\eqn{eq:ballsep} to $(x,v-x)$ gives $\Delta\norm x\leq\norm{v+\lambda Fx}=\norm d$.

For $0\leq\lambda<1$, we have $\lambda\psi\in\F_1$. Applying~\eqn{eq:ballsep} at gain $1$ to $(\lambda x,v-\lambda x)$ gives $\Delta\lambda\norm x\leq\norm{v+F(\lambda x)}=\norm d$. Using this bound in~\eqn{eq:family}, we obtain
\begin{equation}
      \norm x\leq\norm v\leq\norm d+p\lambda\norm x\leq(1+p/\Delta)\norm d.
\end{equation}
Thus every $L^2$ solution satisfies
\begin{equation}\label{eq:prior}
      \norm{x}\leq H\norm d,\qquad H=\max\{\Delta^{-1},1+p/\Delta\}.
\end{equation}

We now prove that $x\in L^2$ by continuation in $\lambda$, following~\cite[proof of Theorem~1]{mr97}. At $\lambda=0$, $v=d$ and $|x|\leq|d|$. Suppose that at some gain $\lambda$ every $d\in L^2$ yields $x\in L^2$.

Let $(x',v')$ solve~\eqn{eq:family} at gain $\lambda'\in[0,\kap]$ for an arbitrary $d\in L^2$. If we truncate $x'$ and $v'$ at $T$, the residual norm in~\eqn{eq:ballsep} still includes the response of $F$ after $T$. Instead, we reproduce $(x',v')$ on $[0,T]$ at gain $\lambda$. The required input on this interval is
\begin{equation}
      v'+\lambda Fx'=d+(\lambda-\lambda')Fx'.
\end{equation}
Since $Fx'\in L^2_e$, truncating the second term at $T$ gives an $L^2$ input
\begin{equation}
      d_T=d+(\lambda-\lambda')\mathbf1_{[0,T]}(Fx').
\end{equation}
At gain $\lambda$, the solution $(\widetilde x,\widetilde v)$ for $d_T$ belongs to $L^2\times L^2$ by hypothesis and agrees with $(x',v')$ on $[0,T]$ by uniqueness. By causality, $F(\mathbf1_{[0,T]}x')$ agrees with $Fx'$ on $[0,T]$, so $\norm{Fx'}_T\leq p\norm{x'}_T$. Applying~\eqn{eq:prior} to $\widetilde x$ gives
\begin{equation}
      \begin{aligned}
            \norm{x'}_T&=\norm{\widetilde x}_T\leq\norm{\widetilde x}\leq H\norm{d_T}\\
            &\leq H\big(\norm d+|\lambda-\lambda'|p\norm{x'}_T\big).
      \end{aligned}
\end{equation}

If $Hp|\lambda-\lambda'|\leq1/2$, then $\tfrac12\norm{x'}_T\leq H\norm d$ for every $T$. Taking $T\to\infty$ gives $\norm{x'}\leq2H\norm d$. Now that $x'\in L^2$,~\eqn{eq:prior} at $\lambda'$ gives $\norm{x'}\leq H\norm d$. Since $H$ and $p$ are independent of $\lambda$, finitely many steps of size at most $1/(2Hp)$ suffice to reach any gain in $[0,\kap]$ from zero.

Returning to~\eqn{eq:loop}, let $\phi\in\F_{\kap}$ and $r_1,r_2\in L^2$. Set $\rho=\norm{r_1}+\norm{r_2}$, so $\norm d=\norm{r_2+Fr_1}\leq(1+p)\rho$. With $\lambda=\kap$ and $\psi=\phi/\kap$,~\eqn{eq:prior} and $u=r_1-\kap x$ give
\begin{equation}
      \begin{aligned}
            \norm u&\leq\norm{r_1}+\kap H\norm d\leq\big(1+\kap H(1+p)\big)\rho,\\
            \norm u+\norm v&\leq(1+p)\norm u+\norm{r_2}\leq c\rho,
      \end{aligned}
\end{equation}
where
\begin{equation}\label{eq:gain}
      c=1+(1+p)\big(1+\kap H(1+p)\big).
\end{equation}
The truncation argument following~\eqn{eq:ports} gives the same bound on every finite horizon for inputs in $L^2_e$. For fixed $r$, the same $c$ works for all $F$ satisfying~\eqn{eq:radius} and all $\phi\in\F_{\kap}$.

\subsection{A Uniform Lower Bound on the Nyquist Limit} \label{subsec:linear_margin}
The conjecture requires $k<k_N(F)$. For every $F$ satisfying~\eqn{eq:radius}, we show that
\begin{equation}
      k_N(F)\geq\kap+e_0,\qquad e_0=\frac{1}{2(1+c)},
\end{equation}
where $c$ is given by~\eqn{eq:gain}. Fix $q\in[0,\kap+e_0]$. Since $q<2$ and $|d_F|\leq\eta$, we have $1+qd_F\geq1-2\eta>0$. It remains to prove that $A_q$ is Hurwitz.

Let $v\in L^2_e$ satisfy $v=f+F(-qv)$ for some $f\in L^2([0,\infty))$. To apply~\eqn{eq:ports} even for $q>\kap$, set $\ell=\min\{q,\kap\}$ and write $u=-qv=(\ell-q)v-\ell v$. Thus $(u,v)$ solves~\eqn{eq:loop} with $\phi(v)=\ell v$, $r_1=(\ell-q)v\in L^2_e$, and $r_2=f$. By~\eqn{eq:ports},
\begin{equation}
      \norm v_T\leq c\big((q-\ell)\norm v_T+\norm f_T\big).
\end{equation}
Since $c(q-\ell)\leq ce_0<1/2$, we have $\norm v_T\leq2c\norm f_T$ for every $T$. Letting $T\to\infty$ gives $\norm v\leq2c\norm f$.

We now represent the effect of the initial state as an input. For any real $z_0$, let $z(t)=e^{A_qt}z_0$ and set
\begin{equation}
      v(t)=\frac{Cz(t)}{1+qd_F},\qquad f(t)=Ce^{At}z_0.
\end{equation}
With $u=-qv$,~\eqn{eq:Aq} gives $\dot z=Az+Bu$, and variation of parameters yields $Cz=f+g\ast u$. Thus $v=Cz+d_Fu=f+Fu$. Since $A$ is Hurwitz, $f\in L^2$. The bound $\norm v\leq2c\norm f$ therefore gives $v\in L^2$, so $Ce^{A_qt}z_0=(1+qd_F)v\in L^2$.

Let $w$ be an eigenvector of $A_q$ with eigenvalue $\mu$. Applying the preceding result to the real and imaginary parts of $w$ gives $Ce^{A_qt}w=e^{\mu t}Cw\in L^2([0,\infty);\mathbb C)$. If $\real\mu\geq0$, this forces $Cw=0$. Then~\eqn{eq:Aq} gives $Aw=A_qw=\mu w$, contradicting the assumption that $A$ is Hurwitz. Hence $A_q$ is Hurwitz for every $q\in[0,\kap+e_0]$.

\subsection{Exponential Stability of the Nominal Closed Loop}
Fix a minimal realization $P_r(s)=C(sI-A)^{-1}B$ and let $\phi\in\F_{\kap}$. Since $P_r$ is stable and the realization is minimal, $A$ is Hurwitz. Here we use $|\cdot|$ for the Euclidean norm and $\norm{\cdot}$ for the induced matrix norm. Signal norms are taken on $[0,\infty)$.

In the unforced loop, $\dot z=Az-B\phi(Cz)$. The right-hand side vanishes at the origin and is globally Lipschitz with constant $L_0=\norm A+\kap\norm B\norm C$. Each initial state $z_0$ therefore determines a unique global solution. With $v=Cz$, variation of parameters yields
\begin{equation}\label{eq:nominal_state}
      z(t)=e^{At}z_0-\int_0^t e^{A(t-s)}B\phi(v(s))\,ds.
\end{equation}
Multiplying by $C$ gives $v=d-P_r\phi(v)$, where $d(t)=Ce^{At}z_0$. Here $d\in L^2$ because $A$ is Hurwitz. The equation for $v$ is~\eqn{eq:family} with $F=P_r$, $\lambda=\kap$, and $\psi=\phi/\kap$. Since $x=\phi(v)/\kap$,~\eqn{eq:prior} gives $\norm{\phi(v)}_{L^2}\leq\kap H\norm d_{L^2}$. Young's convolution inequality applied to~\eqn{eq:nominal_state} yields
\begin{equation}\label{eq:nominal_state_energy}
      \begin{aligned}
            \norm z_{L^2}&\leq\norm{e^{A\cdot}z_0}_{L^2}+\norm{e^{A\cdot}B}_{L^1}\norm{\phi(v)}_{L^2}\\
            &\leq H_0|z_0|
      \end{aligned}
\end{equation}
for some $H_0>0$ independent of $z_0$ and $\phi$, since $e^{At}$ decays exponentially and $H$ is uniform over $\psi\in\F_1$.

Since the system is autonomous, we can apply~\eqn{eq:nominal_state_energy} to $s\mapsto z(t+s)$ with initial state $z(t)$. This gives
\begin{equation}
      V(t)\coloneqq\int_t^\infty |z(s)|^2\,ds\leq H_0^2|z(t)|^2.
\end{equation}
Since $V'(t)=-|z(t)|^2$, we have $V'(t)\leq -V(t)/H_0^2$ and hence $V(t)\leq e^{-t/H_0^2}V(0)$.

To bound $|z(t)|$ in terms of $V(t)$, we use $|\dot z|\leq L_0|z|$. For $0\leq h\leq1$, Gronwall's inequality applied to $s\mapsto |z(t+h-s)|$ on $[0,h]$ gives $|z(t+h)|\geq e^{-L_0h}|z(t)|$. Squaring and integrating over $0\leq h\leq1$ yields $V(t)\geq e^{-2L_0}|z(t)|^2$. Combining this with the decay estimate for $V$ and $V(0)\leq H_0^2|z_0|^2$, we obtain
\begin{equation}
      |z(t)|\leq e^{L_0}\sqrt{V(t)}\leq e^{L_0}H_0e^{-t/(2H_0^2)}|z_0|.
\end{equation}
Both $L_0$ and $H_0$ are independent of $\phi$, so the origin is globally exponentially stable uniformly over $\phi\in\F_{\kap}$. This completes the proof of Theorem~\ref{thm:main}.

\subsection{Robustness of the Counterexample}
\begin{corollary}\phantomsection\label{cor:robust}
Fix $0<r\leq10^{-6}$ and let $F$ be a stable, proper, real rational SISO plant satisfying~\eqn{eq:radius}. Then $F$ is a counterexample to the Carrasco conjecture for every $k\in[k_1,\kap]$, where $k_1=1+5\cdot10^{-8}$.
\end{corollary}
\begin{proof}
By Sections~\ref{subsec:wellposed}--\ref{subsec:linear_margin}, $\kap<k_N(F)$ and the interconnection is absolutely stable at $k=\kap$. For $0\leq k<\kap$, absolute stability follows from $\F_k\subseteq\F_{\kap}$. Since~\eqn{eq:radius} implies~\eqn{eq:two_close}, Lemma~\ref{lem:two_freq_robust} rules out a strict OZF certificate for every $k\geq k_1$.
\end{proof}
\section{Unbounded Conservatism of OZF Multipliers}
\label{sec:cons}
For $P$ in Table~\ref{tab:plant}, the uniform gain bound~\eqn{eq:ports} holds at $k=\kap$, above the OZF margin of one. A loop transformation maps any finite slope bound for $P+1/\kap$ to one below $\kap$ for $P$.

We show that $P+1/\kap$ has an infinite absolute-stability margin and a finite OZF margin. Both conclusions remain valid when we restore strict properness with a first-order low-pass filter (Theorem~\ref{thm:infinite}). By perturbing the filtered plant, we obtain arbitrarily large values of $k_{\rm{abs}}/k_{\rm{OZF}}$ with both margins finite (Corollary~\ref{cor:finite}).

\subsection{A Loop Transformation} \label{sec:transform}
\begin{proposition}\phantomsection\label{prop:transform}
Let $P$ be a stable, proper, real rational SISO plant with OZF margin $a>0$. Suppose that for some finite $K>a$, the loop with $P$ is well-posed and satisfies~\eqn{eq:ports} with the same $c$ for all $\phi\in\F_K$. For $d=1/K$ and $F_0=P+d$,
\begin{equation}
      k_{\rm{abs}}(F_0)=\infty,\qquad k_{\rm{OZF}}(F_0)=\frac{Ka}{K-a}.
\end{equation}
\end{proposition}
\begin{proof}
Fix $k\geq0$ and $\phi\in\F_k$. With $F=F_0$,~\eqn{eq:loop} gives $v=r_2+Pu+d(r_1-\phi(v))$. We therefore set $w=J(v)\coloneqq v+d\phi(v)$. The secant slopes of $J$ lie in $[1,1+dk]$, so $J$ is continuous and strictly increasing, with $J(v)\to\pm\infty$ as $v\to\pm\infty$. Its inverse on $\R$ is $1$-Lipschitz.

Let $\psi=\phi\circ J^{-1}$. For $v_1\ne v_2$, let $w_i=J(v_i)$ and let $m\in[0,k]$ be the secant slope of $\phi$ between $v_1$ and $v_2$. Since $w_1-w_2=(1+dm)(v_1-v_2)$,
\begin{equation}
      \frac{\psi(w_1)-\psi(w_2)}{w_1-w_2}=\frac{m}{1+dm}\eqqcolon q(m).
\end{equation}
As $q$ is increasing, $0\leq q(m)\leq q(k)<1/d=K$. Since $\psi(0)=0$, we have $\psi\in\F_{q(k)}\subseteq\F_K$.

Substituting $\phi(v)=\psi(w)$ gives
\begin{equation}
      u=r_1-\psi(w),\qquad w=r_2+dr_1+Pu.
\end{equation}
By hypothesis, the loop with $P$ and $\psi$ is well-posed for the inputs $(r_1,r_2+dr_1)$. The substitutions $w(t)=J(v(t))$ and $v(t)=J^{-1}(w(t))$ are causal and preserve $L^2_e$ since both $J$ and $J^{-1}$ are Lipschitz and vanish at zero. Thus $v=J^{-1}(w)$ recovers the unique solution for $F_0$. Since $\norm v_T\leq\norm w_T$ and $\norm{r_2+dr_1}_T\leq\norm{r_2}_T+d\norm{r_1}_T$,~\eqn{eq:ports} holds for $F_0$ with constant $(1+d)c$. As $k$ was arbitrary, $k_{\rm{abs}}(F_0)=\infty$.

To compute the OZF margin, note that
\begin{equation}\label{eq:transform}
      1+kF_0=(1+dk)(1+q(k)P).
\end{equation}
By~\eqn{eq:strict}, $(M,\delta)$ is a strict OZF certificate for $P$ at $q(k)$ if and only if $(M,(1+dk)\delta)$ is one for $F_0$ at $k$. Since $a<K$, all slope bounds for which $P$ admits a strict OZF certificate lie in the range $[0,K)$ of $q$. The inverse $q^{-1}(t)=t/(1-dt)$ is continuous and increasing on $[0,a]$. Thus $k_{\rm{OZF}}(F_0)=q^{-1}(a)=Ka/(K-a)$, even if the supremum $a$ is not attained.
\end{proof}
\subsection{Restoring Strict Properness with a First-Order Filter} \label{sec:lag}
Take $P=P_{10^{-6}}$ from Table~\ref{tab:plant}, $K=\kap$, and $d=1/K$. By Theorem~\ref{thm:main}, the loop with $P$ satisfies~\eqn{eq:ports} with the same $c$ for all $\phi\in\F_K$. Since $k_{\rm{OZF}}(P)=1$, Proposition~\ref{prop:transform} gives $k_{\rm{abs}}(F_0)=\infty$ and $k_{\rm{OZF}}(F_0)=100001$ for $F_0=P+d$. To remove the direct feedthrough $d$, set
\begin{equation}\label{eq:lag}
      F_\tau(s)=\frac{P(s)+d}{1+\tau s},\qquad \tau>0.
\end{equation}
To prove Theorem~\ref{thm:infinite}, we must choose a single $\tau$ that works for every finite slope bound $k$. At each fixed frequency, $F_\tau(\ii\omega)\to F_0(\ii\omega)$ as $\tau\downarrow0$. Yet $\norm{F_\tau-F_0}_\infty\geq d$, since $F_\tau(\ii\omega)\to0$ and $F_0(\ii\omega)\to d$ as $|\omega|\to\infty$.

\emph{Step 1. Choosing the filter.} Let $L\coloneqq\sup\limits_{\omega\in\R}|\omega P(\ii\omega)|$, which is finite because $P$ is stable and strictly proper. With $\eta$ and $k_1$ as in Lemma~\ref{lem:two_freq_robust}, choose $\tau>0$ small enough that
\begin{equation}\label{eq:filter_choice}
      \tau cKL<1/2,\qquad |F_\tau(\ii j)-F_0(\ii j)|<\eta\quad(j=1,3).
\end{equation}
The first inequality will be used in the gain estimate. The other two give an upper bound on the OZF margin.

Adding $d$ preserves all four poles of $P$. For small enough $\tau$, the new pole $-1/\tau$ is distinct from them and cannot cancel since $P(-1/\tau)+d\to d>0$. Fix such a $\tau$ satisfying~\eqn{eq:filter_choice}. Then $F_\tau$ is stable and strictly proper of McMillan degree five.

\emph{Step 2. Bounding the OZF margin.} Replacing $P$ by $F_\tau-d$ in the identity~\eqn{eq:transform} gives
\begin{equation}
      1+kF_\tau=(1+dk)\big[1+q(k)(F_\tau-d)\big],
\end{equation}
where $q(k)=k/(1+dk)$. Although $\norm{F_\tau-d-P}_\infty\geq d>\eta$, Lemma~\ref{lem:two_freq_robust} requires closeness to $P$ only at $j=1,3$. Since $F_0=P+d$,~\eqn{eq:filter_choice} gives~\eqn{eq:two_close} for $F=F_\tau-d$.

To ensure $q(k)\geq k_1$, set $B_*\coloneqq2/(1-d)=200002$. For $k\geq B_*$, monotonicity of $q$ gives
\begin{equation}
      q(k)\geq q(B_*)=200002/200001>k_1.
\end{equation}
Thus for each $M$ in the enlarged signed class, Lemma~\ref{lem:two_freq_robust} gives $J_{F_\tau-d,q(k)}(j)\leq0$ for some $j\in\{1,3\}$. Multiplying by $1+dk>0$ gives $J_{F_\tau,k}(j)\leq0$. For sufficiently small $k>0$, taking $M=1$ gives $J_{F_\tau,k}(\omega)\geq1-k\norm{F_\tau}_\infty>0$ for all $\omega$. Hence $0<k_{\rm{OZF}}(F_\tau)\leq B_*$.

\emph{Step 3. Applying the gain bound for $P$.} Fix any finite $k\geq0$ and $\phi\in\F_k$. As in Section~\ref{subsec:wellposed}, the loop is well-posed for any stable strictly proper plant $F$. If $B_0$ bounds its impulse response, choosing $\beta>kB_0$ makes $u\mapsto r_1-\phi(r_2+Fu)$ a contraction with factor at most $kB_0/\beta$ in the norm $\norm{e^{-\beta\cdot}u}_T$ on every $[0,T]$.

Fix $r_1,r_2\in L^2_e$ and $T>0$. Realize $F_\tau$ by passing $u$ first through the filter and then through $P+d$. With $z$ the filter output, the feedback equations are
\begin{equation}\label{eq:filter}
      \begin{aligned}
            \tau\dot z&=u-z,\qquad z(0)=0,\qquad w=Pz,\\
            v&=r_2+w+dz,\qquad u=r_1-\phi(v).
      \end{aligned}
\end{equation}
To recover the nonlinearity $\psi$ from Section~\ref{sec:transform}, first hold $w$ fixed and set $r_1=r_2=0$ in the filter equation. Then $\tau\dot z=-\phi(w+dz)-z$, so the equilibrium satisfies $z_*=-\phi(w+dz_*)$. Writing $v_*=w+dz_*$ gives $v_*+d\phi(v_*)=w$. Thus $z_*=-\psi(w)$, where $\psi=\phi\circ(I+d\phi)^{-1}$ belongs to $\F_K$ for every finite $k$.

Along the solution of~\eqn{eq:filter}, set $z_*(t)=-\psi(w(t))$ and $e=z-z_*$. Then $z=e-\psi(w)$ and $w=Pz$ satisfy~\eqn{eq:loop} with plant $P$, nonlinearity $\psi$, and inputs $(e,0)$. Thus~\eqn{eq:ports} gives
\begin{equation}\label{eq:nomtrack}
      \norm z_T+\norm w_T\leq c\norm e_T.
\end{equation}
It therefore suffices to bound $\norm e_T$ in terms of the exogenous inputs. Using $z_*=-\phi(w+dz_*)$, we write
\begin{equation}
      \begin{aligned}
            u-z_*&=r_1-[\phi(r_2+w+dz)-\phi(w+dz)]\\
                 &\quad-[\phi(w+dz)-\phi(w+dz_*)].
      \end{aligned}
\end{equation}
The first bracket has magnitude at most $k|r_2|$. In the second, the arguments differ by $d\,e$, so monotonicity gives $e[\phi(w+dz)-\phi(w+dz_*)]\geq0$. Taking the inner product with $e$ on $[0,T]$, we use $u-z_*=u-z+e$ and Cauchy--Schwarz to obtain
\begin{equation}\label{eq:filter_upper}
      \ip e{u-z}_T+\norm e_T^2
      \leq \norm e_T(\norm{r_1}_T+k\norm{r_2}_T).
\end{equation}

\emph{Step 4. A lower bound on $\ip e{u-z}_T$.} Our aim is to show $\ip e{u-z}_T\geq-\tau cKL\norm e_T^2$. By~\eqn{eq:filter_choice}, this leaves at least $\norm e_T^2/2$ on the left of~\eqn{eq:filter_upper}. 

Extend all signals by zero to negative times and write $\Delta_h f(t)=f(t)-f(t-h)$ for $h>0$. Since $u-z=\tau\dot z$, we first derive a lower bound on $\ip e{\tau\Delta_h z/h}_T$ that is uniform in $h$. To apply Plancherel's theorem without assuming $z\in L^2([0,\infty))$, set $\widetilde w=P(\mathbf1_{[0,T]}z)$ on $\R$. By causality, $\Delta_h\widetilde w=\Delta_h w$ on $[0,T]$. The Fourier symbol $(1-e^{-\ii\omega h})P(\ii\omega)$ of $\Delta_h P$ has modulus at most $hL$ since $|1-e^{-\ii\omega h}|\leq h|\omega|$. The $K$-Lipschitz bound on $\psi$ and Plancherel's theorem give
\begin{equation}
      \norm{\Delta_h z_*}_T\leq K\norm{\Delta_h w}_T \leq hKL\norm z_T.
\end{equation}
Since $e$ vanishes at negative times, $\norm{T_{-h}e}_T\leq\norm e_T$. Thus $\ip e{\Delta_h e}_T=\norm e_T^2-\ip e{T_{-h}e}_T\geq0$. Using $\Delta_h z=\Delta_h e+\Delta_h z_*$ and Cauchy--Schwarz, we obtain
\begin{equation}
      \begin{aligned}
            \ip e{\tau\Delta_h z/h}_T&\geq-(\tau/h)\norm e_T\norm{\Delta_h z_*}_T\\
            &\geq-\tau KL\norm e_T\norm z_T.
      \end{aligned}
\end{equation}

Truncating $z$ at $T$ could introduce a jump there. To pass to the limit as $h\downarrow0$, let $\tilde z$ be the filter output for the truncated input $\tilde u=\mathbf1_{[0,T]}u$. By causality, $\tilde z=z$ up to $T$. On $\R$ we have
\begin{equation}
      \begin{aligned}
            \frac{\tau}{h}\widehat{\Delta_h\tilde z}&=\frac{\tau(1-e^{-\ii\omega h})}{h(1+\ii\tau\omega)}\widehat{\tilde u}\\
            &\longrightarrow\frac{\ii\tau\omega}{1+\ii\tau\omega}\widehat{\tilde u}
            =\widehat{\tilde u}-\widehat{\tilde z}\quad\text{a.e.}
      \end{aligned}
\end{equation}
Both factors multiplying $\widehat{\tilde u}$ have modulus at most $\tau|\omega|/|1+\ii\tau\omega|\leq1$. Thus $4|\widehat{\tilde u}|^2\in L^1(\R)$ bounds the squared difference. The dominated convergence theorem and Plancherel's theorem give $\tau\Delta_h\tilde z/h\to\tilde u-\tilde z$ in $L^2(\R)$. On $[0,T]$ this gives $\tau\Delta_h z/h\to u-z$ in $L^2$, so
\begin{equation}\label{eq:delay}
      \ip e{u-z}_T\geq-\tau KL\norm e_T\norm z_T.
\end{equation}

\emph{Step 5. The gain bound for $F_\tau$.} Combining~\eqn{eq:delay} with~\eqn{eq:nomtrack} gives $\ip e{u-z}_T\geq-\tau cKL\norm e_T^2$. Substituting in~\eqn{eq:filter_upper} and dividing by $\norm e_T$ when positive gives
\begin{equation}
      (1-\tau cKL)\norm e_T\leq\norm{r_1}_T+k\norm{r_2}_T.
\end{equation}
This also holds when $\norm e_T=0$. By~\eqn{eq:filter_choice}, $1-\tau cKL>1/2$ independently of $k$. Finally,~\eqn{eq:filter} and~\eqn{eq:nomtrack} give
\begin{equation}
      \begin{aligned}
            \norm v_T&\leq\norm{r_2}_T+(1+d)c\norm e_T,\\
            \norm u_T&\leq\norm{r_1}_T+k\norm v_T.
      \end{aligned}
\end{equation}
Thus the same $F_\tau$ satisfies~\eqn{eq:ports} for every finite $k$, with a constant $c_k$ uniform over $\phi\in\F_k$. This proves Theorem~\ref{thm:infinite}.

\subsection{An Arbitrarily Large Ratio of Finite Margins} \label{sec:finite}
To prove Corollary~\ref{cor:finite}, fix $R>0$ and choose $k_*>B_*\max\{1,R\}$. We perturb $F_\tau$ to obtain a plant $H_\epsilon$ with
\begin{equation}\label{eq:finite_margins}
      0<k_{\rm{OZF}}(H_\epsilon)\leq B_*<k_*\leq k_{\rm{abs}}(H_\epsilon)<\infty.
\end{equation}
By Step~5 of Section~\ref{sec:lag}, the loop with $F_\tau$ satisfies~\eqn{eq:ports} with the same $c_*>0$ for all $\phi\in\F_{k_*}$. For $\epsilon>0$, set
\begin{equation}\label{eq:finite_plant}
      H_\epsilon(s)=F_\tau(s)-\frac{\epsilon}{1+\epsilon^2s}.
\end{equation}
This plant is stable, strictly proper, has McMillan degree at most six, and satisfies $\norm{H_\epsilon-F_\tau}_\infty=\epsilon$. Choose $\epsilon$ small enough that $\epsilon c_*<1/2$ and $d\epsilon<\tau$. Since the inequalities in~\eqn{eq:filter_choice} are strict, we can also require, for $j=1,3$,
\begin{equation}
      |H_\epsilon(\ii j)-F_0(\ii j)|\leq\epsilon+|F_\tau(\ii j)-F_0(\ii j)|<\eta.
\end{equation}
Since $F_0=P+d$, these bounds give~\eqn{eq:two_close} for $H_\epsilon-d$. For $k\geq B_*$, we have $q(k)>k_1$. As in Step~2 of Section~\ref{sec:lag}, we apply Lemma~\ref{lem:two_freq_robust} at $q(k)$ and use~\eqn{eq:transform} to rule out a strict OZF certificate for $H_\epsilon$ at $k$. For small positive $k$, $M=1$ satisfies~\eqn{eq:strict}. Hence $0<k_{\rm{OZF}}(H_\epsilon)\leq B_*$.

For $\phi\in\F_{k_*}$, the loop with $H_\epsilon$ is well-posed by Step~3 of Section~\ref{sec:lag}. Write $v=[r_2+(H_\epsilon-F_\tau)u]+F_\tau u$. By causality, truncating $u$ at $T$ leaves $(H_\epsilon-F_\tau)u$ unchanged on $[0,T]$, so $\norm{(H_\epsilon-F_\tau)u}_T\leq\epsilon\norm u_T$. Applying~\eqn{eq:ports} to $F_\tau$ with the bracketed term as the second input gives
\begin{equation}
      \norm u_T+\norm v_T\leq c_*(\norm{r_1}_T+\norm{r_2}_T+\epsilon\norm u_T).
\end{equation}
Since $\epsilon c_*<1/2$, moving the last term to the left gives~\eqn{eq:ports} with constant $c_*/(1-\epsilon c_*)<2c_*$. Thus $k_{\rm{abs}}(H_\epsilon)\geq k_*$.

To bound this margin from above, we seek a linear gain $q_{\rm lin}>0$ for which $1+q_{\rm lin}H_\epsilon$ has a zero on the positive real axis. As $s\to+\infty$,~\eqn{eq:lag} gives $sF_\tau(s)\to d/\tau$. The time constant $\epsilon^2$ in~\eqn{eq:finite_plant} gives $s\epsilon/(1+\epsilon^2s)\to1/\epsilon$. Since $d\epsilon<\tau$,
\begin{equation}
      \lim_{s\to+\infty}sH_\epsilon(s)=\frac{d}{\tau}-\frac{1}{\epsilon}<0.
\end{equation}
Thus $H_\epsilon(s)$ approaches zero from below. Choose $s_0>0$ so that $g_0=H_\epsilon(s_0)$ lies in $(-1/k_*,0)$. Setting $q_{\rm lin}=-1/g_0$ gives $q_{\rm lin}>k_*$ and $1+q_{\rm lin}g_0=0$.

To see that $s_0$ is a closed-loop eigenvalue, take a minimal realization $(A,B,C,0)$ of $H_\epsilon$ and set $x=(s_0I-A)^{-1}B$. Since $Cx=g_0\ne0$ and $Ax=s_0x-B$,
\begin{equation}
      (A-q_{\rm lin}BC)x=s_0x-(1+q_{\rm lin}g_0)B=s_0x.
\end{equation}
Take $\phi(v)=q_{\rm lin}v$. As in Section~\ref{subsec:linear_margin}, we reproduce the effect of the initial state $x$ by setting $r_1=0$ and $r_2(t)=Ce^{At}x$. Since $A$ is Hurwitz, $r_2\in L^2([0,\infty))$. With $z(0)=0$, the plant equations give $\dot z=Az-q_{\rm lin}Bv$ and $v=r_2+Cz$. Hence $y(t)=z(t)+e^{At}x$ satisfies
\begin{equation}
      \dot y=(A-q_{\rm lin}BC)y,\qquad y(0)=x,\qquad v=Cy.
\end{equation}
Thus $y(t)=e^{s_0t}x$ and $v(t)=g_0e^{s_0t}$, so $v\notin L^2([0,\infty))$. As $\phi\in\F_k$ for all $k\geq q_{\rm lin}$, $k_{\rm{abs}}(H_\epsilon)\leq q_{\rm lin}<\infty$. This proves~\eqn{eq:finite_margins} and yields $k_{\rm{abs}}(H_\epsilon)/k_{\rm{OZF}}(H_\epsilon)\geq k_*/B_*>R$.

\section{Conclusion} \label{sec:conclusion}
The Carrasco conjecture asks whether a strict OZF certificate is necessary for absolute stability. We disprove the conjecture in continuous time by constructing a family of strictly proper fourth-order plants for which the absolute-stability margin strictly exceeds the OZF margin.

We further show that the conservatism of the OZF criterion is unbounded, even for strictly proper plants. Our fifth-order example has a finite OZF margin and is absolutely stable for every finite slope bound. We also construct plants of order at most six for which both margins are finite and the absolute-stability margin exceeds the OZF margin by an arbitrarily large factor.

\section*{Acknowledgment}
The authors used ChatGPT and Codex to assist with initial mathematical derivations and manuscript preparation. The authors critically examined, verified, and refined the mathematical arguments and results and take full responsibility for the content of the paper.

\section*{References}
\renewcommand{\UrlBreaks}{\do\/}
\bibliographystyle{IEEEtran}
\bibliography{refs}
\begin{IEEEbiography}[{\includegraphics[width=1in,height=1.25in,clip,keepaspectratio]{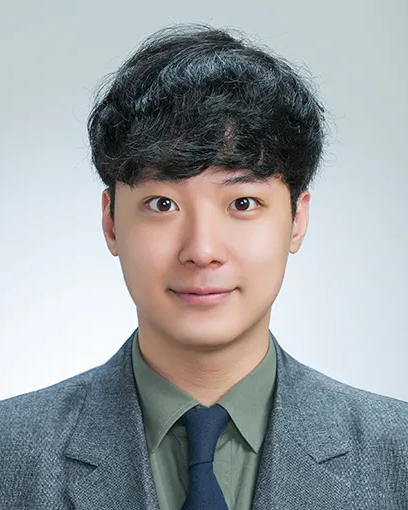}}]{Juho Bae} received the B.S. degree in electrical engineering with a minor in mathematical sciences from the Korea Advanced Institute of Science and Technology (KAIST) in 2025. He is a graduate student in mechanical engineering at the Massachusetts Institute of Technology (MIT), where he conducts research at the Laboratory for Information and Decision Systems (LIDS). His research interests span control theory, the mathematical foundations of machine learning, and safe autonomy. He received the MIT Presidential Graduate Fellowship in 2026. He was named an Excellent Reviewer by the \emph{Journal of Guidance, Control, and Dynamics} for 2025--2026.
\end{IEEEbiography}
\begin{IEEEbiography}[{\includegraphics[width=1in,height=1.25in,clip,keepaspectratio]{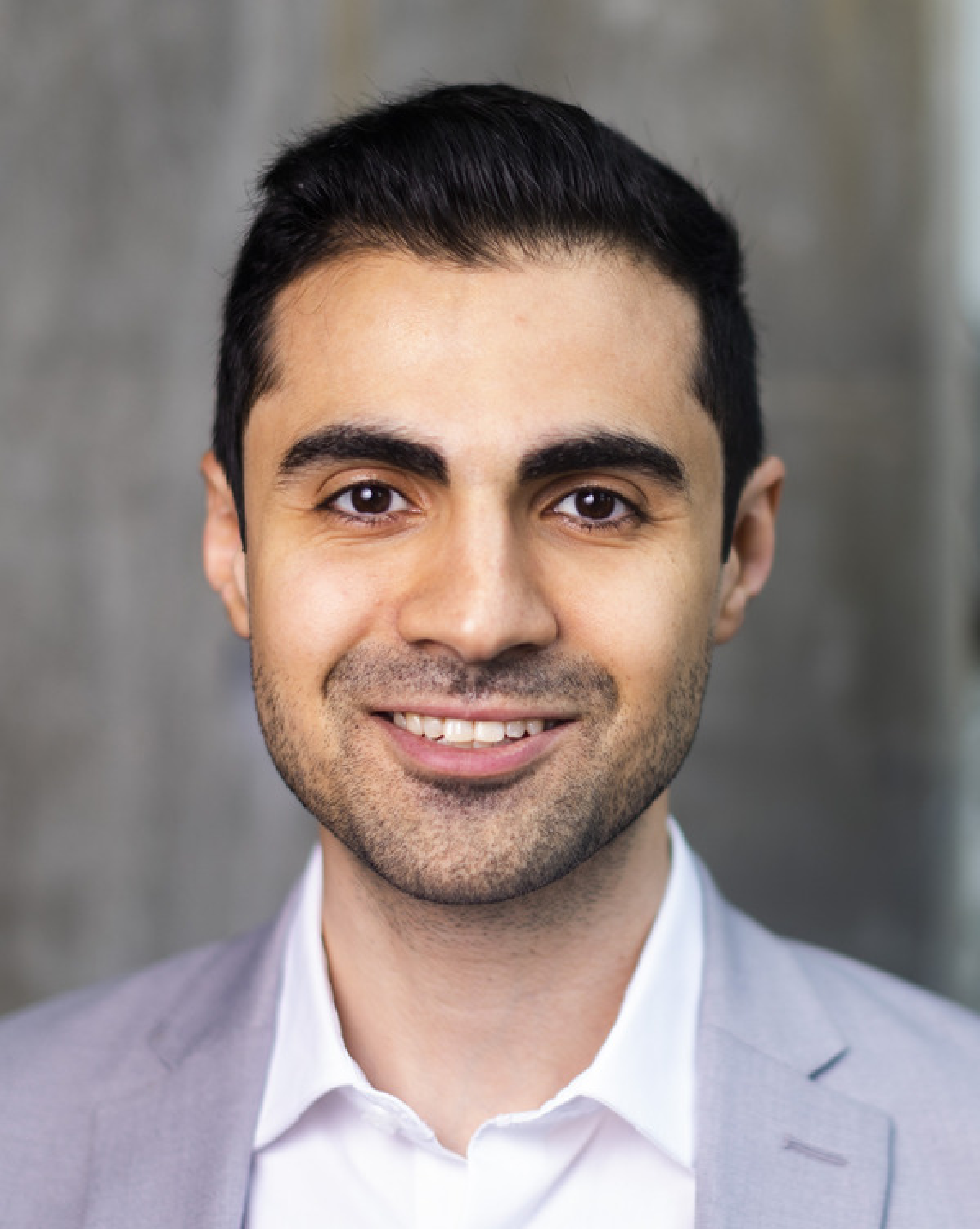}}]{Navid Azizan} is currently the Alfred H. (1929) and Jean M. Hayes Associate Professor at MIT, in the Laboratory for Information and Decision Systems (LIDS), Department of Mechanical Engineering, and the Institute for Data, Systems and Society (IDSS). He obtained his PhD in Computing and Mathematical Sciences (CMS) from the California Institute of Technology (Caltech) in 2020, his MSc in electrical engineering from the University of Southern California in 2015, and his BSc in electrical engineering and physics from Sharif University of Technology in 2013. Prior to joining MIT, he completed a postdoc at Stanford University in 2021. Additionally, he was a research scientist intern at Google DeepMind in 2019. His research interests broadly lie in machine learning, systems and control, and mathematical optimization. He is a recipient of several awards, including the National Science Foundation CAREER Award, research awards from Amazon, Google, and MathWorks, among others, and the inaugural Information Theory and Applications (ITA) “Sun” (Gold) Graduation Award. His work has been recognized with best paper awards at several venues, including Learning for Dynamics and Control (L4DC), the INFORMS Junior Faculty Paper Competition, and ACM Greenmetrics. He was named to the list of Outstanding Academic Leaders in Data by CDO Magazine for two consecutive years in 2024 and 2023. His teaching and mentorship have been recognized with the Joseph A. Martore (1975) Excellence in Teaching Award, the Frank E. Perkins Award for Excellence in Graduate Advising (MIT Institute Award), and the UROP Outstanding Mentor Award.
\end{IEEEbiography}
\end{document}